\documentclass[manuscript]{acmart}

\usepackage{xspace}
\usepackage{tcolorbox}
\usepackage{fontawesome5} 
\usepackage{enumitem}
\usepackage{wrapfig}

\tcbuselibrary{listings,breakable}

\usepackage{soul}
\usepackage[table]{xcolor}   
\usepackage{colortbl}        
\usepackage{booktabs}
\definecolor{gapPink}{HTML}{EC4899}   
\definecolor{gapBlue}{HTML}{2563EB}   
\definecolor{gapBrown}{HTML}{8B5E34}  
\usepackage{framed}
\usepackage[strict]{changepage}
\usepackage{tabularx}
\usepackage{booktabs}
\definecolor{archIdentifiergreen}{HTML}{4CA154}

\usepackage{xcolor}
\definecolor{goalc}{HTML}{E69F00}
\definecolor{ideac}{HTML}{56B4E9}
\definecolor{beliefc}{HTML}{009E73}
\definecolor{thoughtc}{HTML}{CC79A7}

\newif\ifdraft     
\drafttrue       

\newcommand{\quoteTA}[1]{{\footnotesize\faMicrophone}\,\textit{``#1''}}
\newcommand{\quoteEdit}[1]{{\footnotesize\faPen}\,\textit{``#1''}}
\newcommand{\quotePrompt}[1]{{\footnotesize\faCommentDots}\,\textit{``#1''}}

\newcommand{\quoteNudge}[1]{{\footnotesize\faBell}\,\textit{``#1''}}

\usepackage{adjustbox}

\AtBeginDocument{%
  }

\acmISBN{978-1-4503-XXXX-X/2018/06}

\newcommand{\BCgaps}{Bounded Capacity\xspace}
\newcommand{\HAIgaps}{HAI\xspace}
\newcommand{\WQgaps}{Writing\xspace}

\newcommand{\tool}{\textsc{Athena}\xspace}

\newcommand{\swatch}[1]{\textcolor{#1}{\rule[-0.05em]{0.75em}{0.75em}}\hspace{0.35em}}

\newtcolorbox{takeaway}[1][]{
  enhanced,
  breakable,
  colback=gray!5,
  colframe=gray!60,
  boxrule=0.4pt,
  left=6pt, right=6pt, top=5pt, bottom=5pt,
  fonttitle=\bfseries\small,
  title={#1},
  coltitle=black,
  colbacktitle=gray!18,
  sharp corners=downhill,
  before skip=8pt, after skip=8pt
}

\DeclareRobustCommand{\cirfeat}[2]{%
  \smash{%
    \tikz[baseline=(char.base)]{
      \node[
        circle,
        inner sep=0.6pt,
        outer sep=0pt,
        fill=#1
      ] (char) {\color{white}{#2}};
    }%
  }%
}

\definecolor{reviewgreen}{HTML}{1E5631} 
\newif\ifshowreview
\showreviewfalse

\DeclareRobustCommand{\boxreview}[2]{%
  \ifshowreview
    \smash{%
      \tikz[baseline=(char.base)]{
        \node[
          rectangle,
          rounded corners=1.8pt,
          inner sep=1.5pt,
          outer sep=0pt,
          fill=#1
        ] (char) {\color{white}{#2}};
      }%
    }%
  \else
    \ignorespaces  
  \fi
}

\definecolor{darkblue}{HTML}{00008B}

\newcommand{\edit}[1]{\ifdraft \textcolor{black}{#1}\else\relax\fi}
\newcommand{\new}[1]{\ifdraft \textcolor{black}{#1}\else\relax\fi}

\begin{document}

\title{Surfacing Latent Reasoning Gaps: Contextualized Nudges from Think-Aloud in AI-Assisted Writing}

\author{Zeinabsadat Saghi}
\orcid{0009-0007-3414-5688}
\email{saghi@usc.edu}
\affiliation{%
  \institution{Thomas Lord Department of Computer Science, University of Southern California}
  \city{Los Angeles}
  \state{CA}
  \country{USA}
}

\author{Sanidhya Sanidhya}
\affiliation{%
  \institution{Thomas Lord Department of Computer Science, University of Southern California}
  \city{Los Angeles}
  \state{CA}
  \country{USA}
}
\email{ssanidhy@usc.edu}

\author{Haocong Jiang}
\affiliation{%
  \institution{Thomas Lord Department of Computer Science, University of Southern California}
  \city{Los Angeles}
  \state{CA}
  \country{USA}
}
\email{allenjia@usc.edu}

\author{Souti Chattopadhyay}
\orcid{https://orcid.org/0000-0003-1644-7344}
\affiliation{%
  \institution{Thomas Lord Department of Computer Science, University of Southern California}
  \city{Los Angeles}
  \state{CA}
  \country{USA}
}
\email{schattop@usc.edu}

\renewcommand{\shortauthors}{Saghi et al.}

\renewcommand{\shortauthors}{Trovato et al.}


\begin{abstract}


\boxreview{reviewgreen}{M1.1, M1.4} \edit{AI writing assistants respond to drafts and prompts but may not see the evolving goals, concerns, and alternatives behind writers' decisions. \boxreview{reviewgreen}{M6} We present \tool{}, a writing environment that compares concurrent think-aloud with draft edits and AI interactions to identify potential reasoning gaps: unresolved divergences between expressed thinking and subsequent activity. \tool{} represents these as thought and action graphs and surfaces six gap types as contextualized nudges, after giving writers time to resolve them. In an exploratory study, 14 participants drafting research proposals used nudges to revisit earlier ideas and examine decisions. \boxreview{reviewgreen}{M1.3} Participants read 72\% of 265 nudges and acted on 73\% of these; 92 of 140 acted-on nudges were associated with an observable revision in reasoning. Responses varied by gap type and writing stage; some reconsideration left drafts unchanged. The findings suggest that comparing writers' expressed thoughts with their activity can reveal opportunities for reflection that draft-based feedback may miss.}
\end{abstract}




\begin{teaserfigure}
  \includegraphics[width=\textwidth]{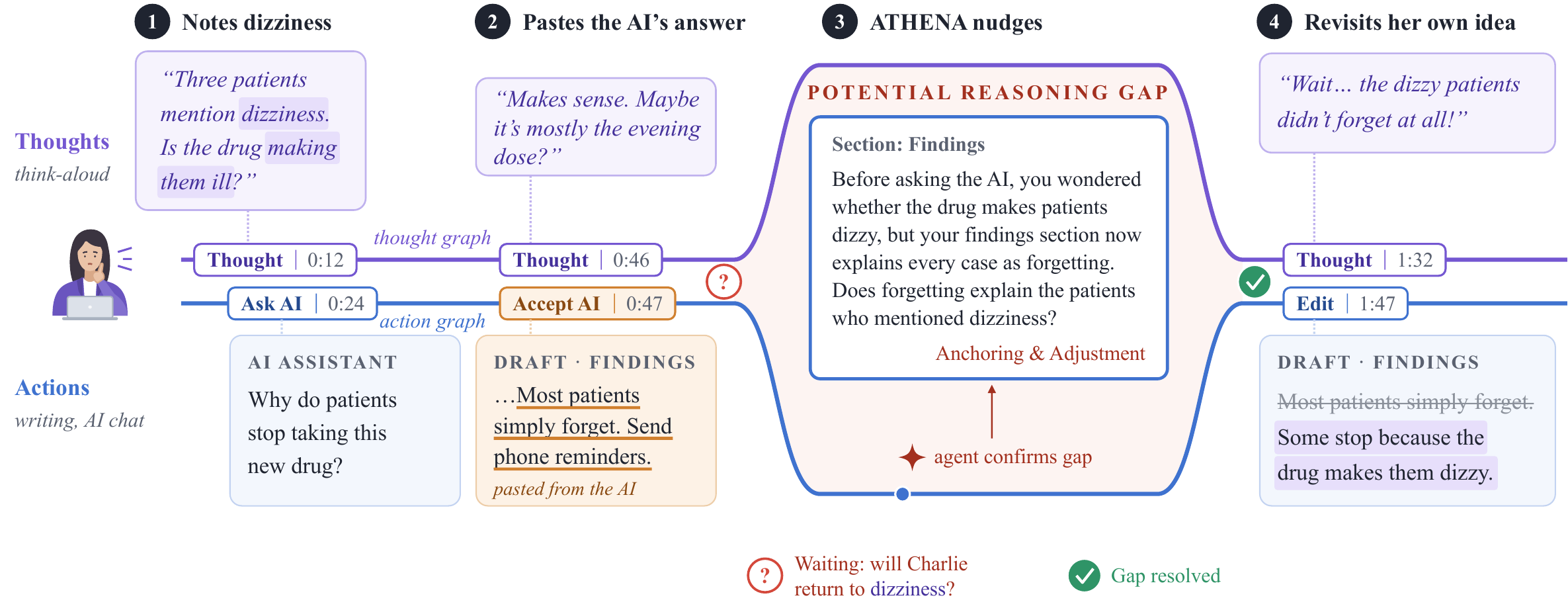}
 \caption{\boxreview{reviewgreen}{M1.4}  \edit{Conceptual overview of \tool{}. \tool{} compares what writers say aloud (thought graph) with what they do (action graph). (1) Charlie, a health researcher, wonders whether a drug makes patients dizzy. (2) She pastes the AI assistant's answer that patients forget and build on it, leaving her dizziness idea without a matching action. (3) When she does not return to it, \tool{} confirms a potential Anchoring \& Adjustment gap and nudges her. (4) She revisits her idea and revises her findings.}}
\label{fig:teaser}
\Description{\edit{Three-panel figure read left to right. Panel 1, ``Ideas get lost, and the AI's idea takes over'': a researcher named Maya sits at a laptop surrounded by thought clouds, such as ``Three patients mention dizziness,'' ``Is the drug making them ill?,'' ``I should also ask about cost,'' and ``I'm not sure. I'll ask the AI.'' An AI chat window shows her prompt, ``Why do patients stop taking this new drug?,'' and the response, ``Most patients simply forget.'' An arrow from the Copy button leads to her report, which now reads ``Patients forget. Send reminders.'' A later thought asks, ``Maybe mostly the evening dose?'' Panel 2, ``ATHENA tracks in real time'': two stacked graphs, ``What she says'' above ``What she does.'' Dashed lines join matching ideas such as ``forgetting.'' The idea ``dizziness'' has no match in the lower graph, so its counterpart is marked ``missing'' and labeled ``gap.'' Panel 3, ``Nudges invite reflection'': her report beside a column of nudge cards, each linked to a passage and labeled with a section and a gap type: anchoring adjustment, verification failure, and a faded, incoming thought abandonment card. Seen from behind, Maya thinks, ``What about the dizziness?''}}
\end{teaserfigure}


\maketitle

\section{Introduction}



\boxreview{reviewgreen}{M3.1} \edit{AI writing assistants can generate arguments, suggest evidence, and draft entire passages, taking on work that previously required writers to develop their own ideas~\cite{monge2025cowriting,park2026authorship}. This assistance can also reduce writers' engagement in evaluating what they produce. AI-generated content can redirect their arguments~\cite{jakesch2023cowriting}, automated claims may be accepted without verification~\cite{skitka1999does}, and knowledge workers report investing less effort in critical thinking when using generative AI~\cite{lee2025impact}. These concerns motivate writing assistants that help writers examine their thinking as well as produce text.}


\boxreview{reviewgreen}{M3.1}
\edit{Researchers have designed AI writing tools that help writers plan arguments~\cite{zhang2023visar}, interpret feedback and develop revision strategies~\cite{zhang2025friction}, and discuss how their drafts address their goals~\cite{liu2026crafting}. Beyond writing, AI systems help users examine decisions by building on the reasons users provide for a choice~\cite{reicherts2025think}, discussing disagreements~\cite{ma2025deliberation}, or critiquing their justifications~\cite{tian2026critical}. Whether delivered after drafting or during composition, this feedback draws on what users have already written in the document or explicitly communicated to the system, such as goals, questions, or reasons for a decision. However, what writers put into words does not fully capture the reasoning behind their choices, leaving the assistant with limited evidence of the goals, concerns, and alternatives informing the draft. These considerations can also change as writers compose, so even previously stated goals may no longer reflect their current thinking.}

\boxreview{reviewgreen}{M1.4, M3.1} \new{Consider Charlie, a health researcher writing a report on why patients stop taking a blood pressure medication. While reviewing interviews, she suspects that dizziness might be a side effect that patients have not recognized. She then asks an AI assistant to help draft the findings, and it suggests framing them around patients forgetting their doses. Charlie develops this framing and recommends phone reminders, without returning to her earlier suspicion. The report may appear coherent, yet its recommendation could overlook a reason patients stopped taking the medication. Without access to Charlie's earlier consideration, the assistant cannot recognize that she had another explanation in mind or prompt her to weigh it against the one she adopted. Feedback on the draft alone would therefore miss an opportunity to help her examine how she reached its conclusions.}

\boxreview{reviewgreen}{M1.2, M6}
\edit{Charlie's example illustrates a potential \emph{reasoning gap}: a divergence between a writer's thinking and subsequent actions that remains unresolved, as when an earlier concern is left unexamined while the writer develops a different explanation. Identifying potential gaps requires capturing both sources as the work unfolds. Writing activity and AI interactions can be recorded through edits, prompts, and accepted responses. Capturing concurrent thoughts requires an additional channel: we use \emph{think-aloud}, in which writers verbalize what they are considering while working. Comparing these records provides a basis for asking whether a divergence between what the writer expressed and what they subsequently did reflects an overlooked concern or a deliberate change of direction.}

\edit{Think-aloud has long been used to study how writers compose~\cite{flower1981cognitive,ericsson1993protocol}. More recently, systems have begun treating spoken thoughts as input for interactive assistance rather than only as data for retrospective analysis. Think-aloud computing captures decisions and process knowledge~\cite{krosnick2021thinkaloud}, PointAloud combines speech with activity context to provide assistance~\cite{gmeiner2026pointaloud}, and Aside supplies programmers' spoken thoughts to an AI assistant~\cite{goenka2026aside}. In writing, systems such as Rambler explore how AI can help users develop and organize spoken material~\cite{lin2024rambler}. Together, these approaches suggest an emerging role for speech in communicating developing ideas to AI. We explore using this channel to connect writers' evolving thoughts with their writing activity and identify opportunities for reflection.}

\boxreview{reviewgreen}{M1.2, M1.4} \edit{We present \tool{} (Assessing Think-aloud to Highlight rEasoNing gAps), a writing environment that compares writers' spoken thoughts with their writing and AI interactions to identify potential reasoning gaps. \tool{} maintains a \emph{thought graph} representing the goals, ideas, and concerns writers express, and an \emph{action graph} representing their edits to the writing draft and exchanges with the AI assistant. When the comparison suggests a gap, \tool{} observes whether the writer addresses it independently before scheduling a short prompt for reflection, or \emph{nudge}, at a pause in typing. In Charlie's case, a nudge could ask: ``You considered dizziness as a reason patients stop taking the medication, but the report focuses on forgetting. Have you weighed these explanations?'' The nudge appears in a panel alongside the draft, leaving Charlie to examine the concern and decide whether to revise her report.}


\boxreview{reviewgreen}{M1.1} \edit{To understand which reasoning gaps writers wanted help examining, what feedback they found useful, and when they wanted to receive it, we conducted a formative study with eight participants using an initial prototype that addressed three literature-grounded gap types. Participants valued reminders of earlier thoughts but identified challenges with interruption timing, unclear feedback, and graphs that became difficult to inspect. These findings informed four design goals concerning timing, groundedness, legibility, and coverage. Together with prior literature, they guided the selection of six gap types across three families: \emph{human--AI interaction} gaps, comprising anchoring on the assistant's framing and accepting its claims without verification; \emph{bounded-capacity} gaps, comprising commitment to one approach without weighing a known alternative and abandonment of an intended line of thought; and \emph{writing} gaps, comprising unsupported claims and unmet task requirements. \tool{} identifies potential instances of these gaps to prompt writers to examine them.}

\boxreview{reviewgreen}{M1.2} \edit{We evaluated \tool{} in an exploratory user study with 14 participants from different research fields and with varying research experience. Each spent about an hour drafting a proposal in their field while thinking aloud and using the integrated AI assistant. Proposal writing requires developing ideas, weighing methods, supporting claims, and addressing explicit requirements. These activities allowed us to examine how participants' evolving thoughts related to their drafts and AI interactions. We collected screen and audio recordings, system logs, a survey, and interviews to investigate:}

\begin{itemize}
    \item \textbf{RQ1:} How did participants react to the nudges for their reasoning gaps?
    \item \textbf{RQ2:} How did nudges affect participants' reasoning for each gap type?
    \item \textbf{RQ3:} How did participants perceive \tool{}'s impact on their reasoning?
\end{itemize}

\boxreview{reviewgreen}{M1.3} \edit{We found that participants used \tool{}'s nudges to revisit earlier thoughts and examine their writing decisions. Participants read 72\% of the 265 nudges and acted on 73\% of those they read; 92 of the 140 acted-on nudges were associated with an observable revision in reasoning. Responses varied by writing stage: idea-level nudges were raised and taken up mainly during planning, while text-level nudges received their highest response during drafting. Twelve participants reported that \tool{} surfaced problems they would have missed, and all 14 reported that the work remained their own. Some participants reconsidered and retained their original choices without changing the draft. Together, these findings suggest that contextualized nudges can support reflection on writing decisions, including reflection that leaves the text unchanged.}




This paper contributes:
\begin{enumerate}
    \item \boxreview{reviewgreen}{M1.3} \edit{A design approach for identifying potential reasoning gaps by comparing writers' concurrent verbalizations with their writing and AI interactions, instantiated in \tool{} through six gap types and contextualized nudges.}

    \item \edit{An empirical account of how writers respond to reasoning-gap nudges across gap types and writing stages, including how they revisit earlier thoughts, reconsider choices without changing their drafts, and sometimes delegate the prompted reflection to AI.}

    \item \edit{Four design guidelines for reasoning-aware assistance, addressing how to ground feedback in writers' own thoughts, present reasoning records, encourage reflection rather than its delegation, and evaluate responses beyond changes to the text.}
\end{enumerate}

\section{Related Work}
\label{sec:related-work}

\edit{We situate \tool{} within research on AI support for human reasoning, writing assistance, and think-aloud as input for contextual support.}

\subsection{AI Support for Human Reasoning}

\boxreview{reviewgreen}{M3.1}
\edit{Concerns about automation bias and reduced critical-thinking effort motivate systems that help users evaluate and develop their own reasoning~\cite{skitka1999does,lee2025impact}. Deliberative systems extend users' rationales~\cite{reicherts2025think}, surface disagreements~\cite{ma2025deliberation}, or critique justifications~\cite{tian2026critical}. Reflective and metacognitive prompts support monitoring and self-regulated learning~\cite{guo2022using}, including the demands of formulating goals, evaluating outputs, and regulating reliance on generative AI~\cite{tankelevitch2024metacognitive}. Such prompts can also encourage broader perspectives during AI-assisted search~\cite{singh2025critical}.}

\boxreview{reviewgreen}{M3.1}
\new{These approaches use supplied rationales, judgments, or task context to support reflection. For ongoing writing, a further opportunity is to identify specific concerns as goals and decisions evolve. \tool{} explores using the relationship between writers' concurrent verbalizations and subsequent activity to identify when a concern may warrant attention.}

\subsection{\edit{AI Support for Writing}}

\boxreview{reviewgreen}{M3.1}
\edit{Prior work distinguishes \emph{outcome-oriented} assistance, which generates or replaces text, from \emph{process-oriented} assistance, which supports goal setting, feedback, and dialogue~\cite{liu2026crafting}. Automated correction tools provide feedback on existing text, whose value depends on writers' interpretation and use~\cite{koltovskaia2020student}. Process-oriented systems scaffold planning, argumentation, and revision: VISAR models goals and argument structures~\cite{zhang2023visar}, intelligent assistants support ideation and evaluation~\cite{goldi2024intelligent}, Friction helps writers formulate revision strategies~\cite{zhang2025friction}, and Writor provides text-linked feedback on writer-selected goals~\cite{liu2026crafting}. Other systems expose revision histories and AI contributions~\cite{siddiqui2026draftmarks,welzel2026overreliance}, or combine writing activity and learner--AI interactions to support reflection~\cite{chen2026dashboard}.}

\boxreview{reviewgreen}{M3.1, M5.1}
\edit{These forms of assistance also raise questions about agency and ownership~\cite{nishal2026agency,park2026authorship,monge2025cowriting}. Professional screenwriters regulate collaboration by planning AI use, evaluating contributions, and adapting their strategies~\cite{tang2026screenwriter}. Preferences for creative control depend on writers' values and practices~\cite{biermann2022tool}, while declared authorship can coexist with limited ownership of AI-generated text~\cite{draxler2024aighostwriter}.}

\boxreview{reviewgreen}{M3.1, M6}
\new{Existing systems establish the value of supporting writing beyond text generation. However, a draft or activity trace may leave unclear whether a writer forgot an intention, reconsidered it, or deferred it. \tool{} adds concurrent verbalizations as context for examining such decisions. Its nudges invite reflection rather than supply replacement prose, and writers choose whether to act on them.}
\boxreview{reviewgreen}{M1.3, M5.1}
\new{These choices aim to support writers' control; they do not by themselves establish a sense of ownership.}

\subsection{\new{Think-Aloud for Contextual Assistance}}

\boxreview{reviewgreen}{M3.1, M4.2, M7}
\edit{Think-aloud protocols capture verbalized thoughts during a task (\emph{concurrent}) or afterward (\emph{retrospective})~\cite{hertzum2024concurrent}. Retrospective reports are vulnerable to forgetting~\cite{russo1989validity}, while the reactivity of concurrent reports depends partly on whether people report current thoughts or explain their reasoning~\cite{ericsson1993protocol,fox2011protocol}. Writing research has long used think-aloud to study composing~\cite{flower1981cognitive}, with evidence of limited effects on writing performance in the tasks examined~\cite{yang2020reactivity}.}

\boxreview{reviewgreen}{M4.2, M3.1}
\edit{Interactive systems increasingly use verbalizations as live input. Think-aloud computing captures design decisions and process knowledge~\cite{krosnick2021thinkaloud}, while ClearFairy elicits unstated rationales through questions~\cite{son2026clearfairy}. PointAloud combines speech and pointer context for documentation and proactive assistance~\cite{gmeiner2026pointaloud}; Aside supplies programmers' spoken thoughts to a coding assistant~\cite{goenka2026aside}; and designers' verbalizations help experts align feedback with their goals~\cite{cheng2026lost}. Other systems organize spoken ideas for exploration~\cite{li2026orality}, support verbal composition~\cite{lin2024rambler}, or track shared goals in meetings~\cite{chen2025track}.}

\boxreview{reviewgreen}{M4.1}
\edit{Prior systems provide evidence that speaking while working can be useful: participants captured process knowledge at effort comparable to written documentation~\cite{krosnick2021thinkaloud} and valued automatic note capture~\cite{gmeiner2026pointaloud}. However, disruption and willingness to adopt think-aloud vary~\cite{cheng2026lost}. These findings motivate exploring its use in individual writing, but do not establish that writers would voluntarily sustain it in everyday practice. Examining when its benefits justify the effort, and in which writing settings, remains future work.}

\boxreview{reviewgreen}{M3.1, M7}
\new{\tool{} explores a further use of this input: relating expressed goals and concerns to subsequent writing and AI interactions to prompt reflection. Concurrent input makes these concerns available while decisions are still developing. However, verbalization may itself encourage reflection, so its contribution must be distinguished from that of the nudges. We return to this distinction and the practicality of sustained use in the discussion and limitations.}

\section{Conceptual Foundation}
\label{sec:gaps}

\boxreview{reviewgreen}{M3.1, M6} \new{Think-aloud and writing activity provide complementary evidence: writers may voice goals or concerns that never appear in their drafts~\cite{flower1981cognitive,ericsson1993protocol}. Comparing them can reveal potential issues. For example, adopting an AI-assisted procedure after specifying that a task must be completed without AI raises a question about whether the change was intended.}

\boxreview{reviewgreen}{M6}
\new{Theories of action motivate examining stated intentions alongside behavior~\cite{argyris1974theory,bratman1987intention,cila2022designing}, while recognizing that plans change as situations unfold~\cite{suchman1987plans}. Empirical work documents intention--action mismatches~\cite{ahmetoglu2021plan,berendt2005privacy,colnago2023reverse,choi2026intent,chen2025track} and differences between users' intentions, perceptions, and activity during AI-assisted work~\cite{observing2025,sergeyuk2026evolving,bhat2026reactive,jakesch2023cowriting}. However, divergence can also reflect deliberate adaptation, postponement, or an unspoken decision~\cite{sheeran2002intention,sheeran2016gap}. Because verbalizations provide only a partial record of reasoning~\cite{ericsson1993protocol,eccles2017think,guss2018thinking}, \tool{} treats divergence as a candidate concern. It examines subsequent activity and contextual explanations before inviting reflection, rather than assuming that inconsistency indicates failure.}

\subsection{Reasoning Gaps}
\label{sec:gaps-definition}

\boxreview{reviewgreen}{M1.2, M6}
\edit{We define a \emph{reasoning gap} as an unresolved divergence between a writer's expressed thinking and their subsequent actions in the draft or with the AI assistant: for example, a requirement the writer states aloud may remain unmet after they treat a passage as complete.} \new{Every gap is therefore defined relative to the writer's think-aloud. The draft and AI interactions show what the writer did, and think-aloud shows what they intended, considered, or checked. For some gaps, the signal is something voiced but not acted on, such as an alternative named but never weighed. For others, it is the absence of expected reasoning in speech, such as adopting an AI claim without voicing any evaluation of it.} \edit{Explicit goals and requirements support consistency checks, while alternatives and doubts provide context for examining decisions without creating an obligation to pursue every possibility.}

\boxreview{reviewgreen}{M3.4} \new{Prior work documents many reasoning lapses in AI-assisted work~\cite{saghi2026cognitive}, of which we examine three that are prevalent, that introduce errors into the work~\cite{skitka1999does, graber2005diagnostic} and erode the writer's own contribution~\cite{park2026authorship, jakesch2023cowriting}, and that people rarely catch without prompting~\cite{bucinca2021trust, chen2025track, saghi2026cognitive} (Table~\ref{tab:initial-gaps}). These are starting points for investigating the approach, rather than an exhaustive taxonomy.}

\begin{table}[t]
    \centering
    \caption{\new{Initial reasoning gaps explored in the formative prototype. These definitions guide assessment of potential gaps; missing evidence of evaluation or follow-through does not establish that it did not occur.}}
    \label{tab:initial-gaps}
    \small
    \begin{tabular}{@{}p{0.19\linewidth}p{0.76\linewidth}@{}}
        \toprule
        \textbf{Gap} & \textbf{Definition and grounding} \\
        \midrule
        Verification Failure &
        Relying on an assistant-generated claim that warrants checking while the writer's think-aloud shows no evaluation of its support. Motivated by research on automation bias and AI reliance~\cite{skitka1999does,lee2025impact,kim2025fostering,spatharioti2025effects,liu2026behavioral}. \\[0.6em]
        
        Premature closure &
        Treating a passage as complete while a requirement the writer has stated or acknowledged remains unmet. Adapts concerns about premature closure and convergence to writing~\cite{croskerry2003importance,graber2005diagnostic,suh2024luminate,wadinambiarachchi2024effects}. \\[0.6em]
        
        Thought Abandonment &
        Losing an idea the writer voiced and intended to develop as attention shifts. Motivated by research on AI suggestions redirecting writers' contributions~\cite{park2026authorship,jakesch2023cowriting,bhat2026reactive}. \\
        \bottomrule
    \end{tabular}
\end{table}

\boxreview{reviewgreen}{M6} Checking may occur elsewhere, requirements may be deferred, and ideas may be deliberately rejected. Nudges therefore ask writers to examine a concern rather than declare their decisions wrong. We next describe the formative prototype (Section~\ref{sec:formative-prototype}). Although the formative prototype initially addressed three reasoning gaps, participants requested broader coverage. We therefore expanded the set of gaps for the final tool and evaluation study, as described in the formative findings and \tool sections.

\section{Formative Study}

We conducted a formative study with eight participants who interacted with \tool to better understand the impact of our design approach.

\subsection{Prototype}
\label{sec:formative-prototype}

\new{
\begin{figure*}[t]
  \centering
  \includegraphics[width=\textwidth]{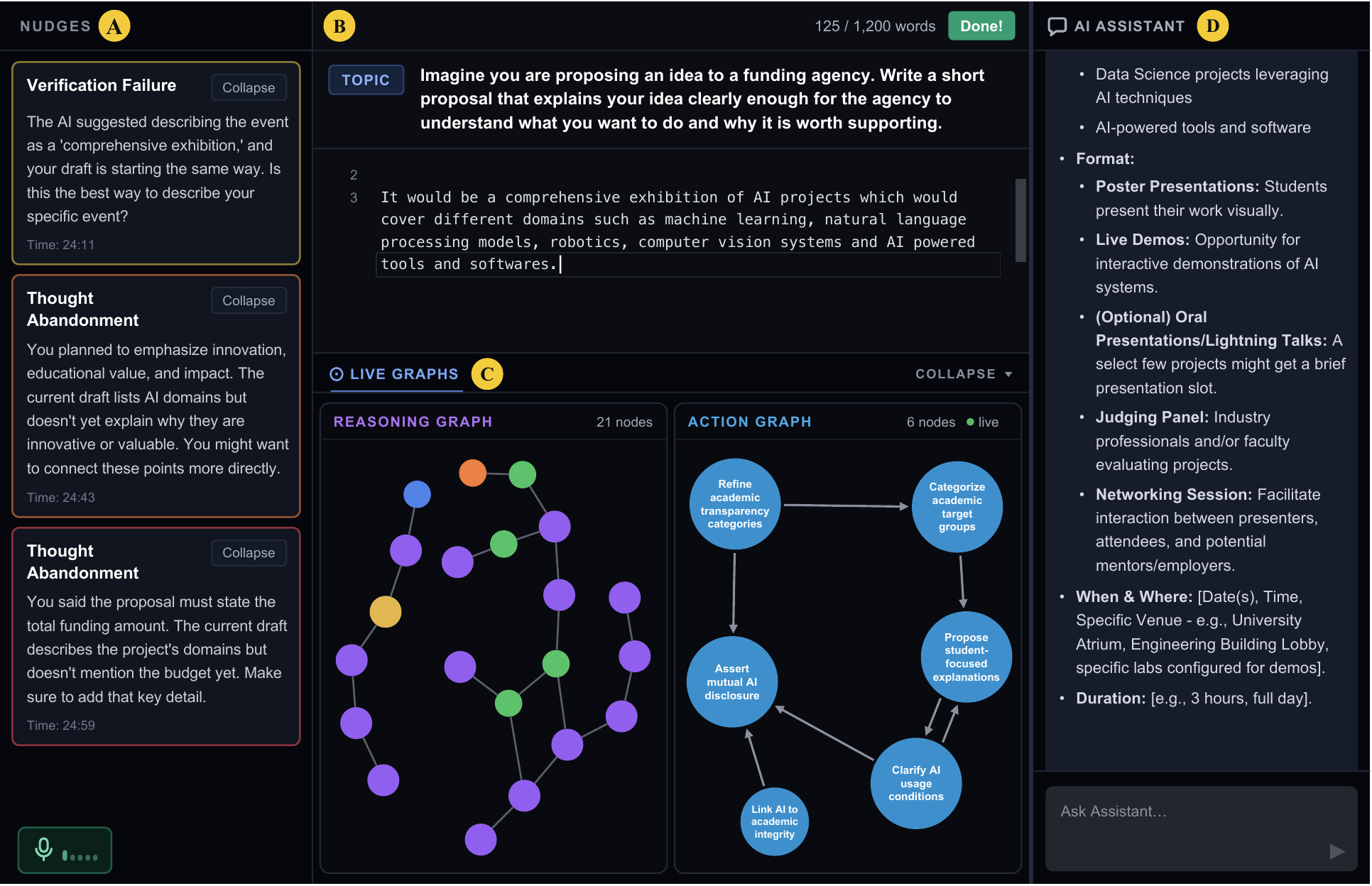}
  \caption{\boxreview{reviewgreen}{M1.4} The formative prototype. (A) The nudge panel lists confirmed gaps as
  cards that quote the writer's own words. (B) The editor holds the task prompt
  and draft. (C) The graph panel shows the thought graph of what the writer
  said beside the action graph of what they did. (D) The AI assistant chat.}
  \Description{A screenshot of the prototype with four regions: a nudge panel
  on the left with three nudge cards, a text editor at the top center, two
  node-link graphs at the bottom center, and an AI assistant chat on the
  right.}
  \label{fig:formative-prototype}
\end{figure*}
}

\boxreview{reviewgreen}{M1.4} Our prototype of \tool{} combined a text editor \new{(Figure~\ref{fig:formative-prototype}B)}, an AI assistant chat
\new{(Figure~\ref{fig:formative-prototype}D)}, a nudge panel \new{(Figure~\ref{fig:formative-prototype}A)}, and a graph panel
\new{(Figure~\ref{fig:formative-prototype}C)}. As participants wrote and thought
aloud, it logged their utterances, draft edits, and assistant exchanges, marking
each AI response as adopted or discarded. From these it built a \emph{thought graph} of what participants said and an
\emph{action graph} of what they did. Comparing them exposed voiced intentions
that participants never acted on, which the draft alone could not reveal.

\subsubsection{\new{Implementation}}
\label{sec:formative-implementation}

Three LLM agents, one per gap, read both graphs and the underlying events. Each
confirmed gap became a short message in the nudge panel
\new{(Figure~\ref{fig:formative-prototype}A)} for participants to read and
answer when they chose. The graph panel
\new{(Figure~\ref{fig:formative-prototype}C)} showed both graphs side by side,
with typed nodes and labeled edges marking branches, re-mentions, revisits, and
dead ends, so each nudge could be traced to its source.

The prototype used Next.js and FastAPI, with Whisper (whisper-large-v3-turbo) for
transcription, Gemini 2.5 Pro and Flash for the graphs, and Gemini 2.5 Pro for
gap detection. Agent instructions and graph
details are in the supplementary
material.\footnote{\url{https://figshare.com/s/e24a4743b7531cd17d98}}

\subsection{Method}
\label{sec:formative-method}
\subsubsection{Participants}
We recruited eight \boxreview{reviewgreen}{M9.1} \edit{student researchers} through institutional mailing lists and snowball sampling (seven men and one woman; aged 22 to 25, \textbf{($M=23.5$, $SD=0.96$)}). Six were master's students, one was a PhD student, and one was a senior undergraduate with prior research experience. All participants reported using LLMs frequently\edit{: on a self-reported frequency scale, six rated their use as ``always'' and two as ``often.''} We refer to them as FP1 to FP8.
\subsubsection{Procedure}
Participants wrote a short research proposal on a topic of their interest, a task that requires them to weigh approaches and meet requirements.
The study was conducted over Zoom and was approved by our institution's \boxreview{reviewgreen}{M1.1} \edit{Institutional Review Board (IRB)}. After giving informed consent, participants watched a five-minute video demonstrating the prototype. We explained that we were evaluating the prototype rather than their performance. They then spent 40 minutes drafting while thinking aloud, using the AI assistant as they wished.
Afterward, we conducted a 20-minute semi-structured interview about the nudges, the graphs, and how these fit into their writing process. The interview guide is in the supplementary material.

\subsubsection{Data Analysis}
One researcher transcribed and de-identified the interviews. Two researchers then \boxreview{reviewgreen}{M9.4} \edit{analyzed the transcripts using reflexive thematic analysis~\cite{braun2006using}, with} two rounds of open coding. In each round, \edit{both researchers coded all eight transcripts independently, then met to discuss their interpretations and develop themes. These discussions served to deepen and challenge each other's interpretations rather than to measure coding agreement.} The \edit{final codes and themes} are in the supplementary material.

\subsection{Findings}

\subsubsection{How Participants Used Nudges and Graphs?}

Our thematic analysis identified four ways participants used the prototype: two concerned the nudges and the capture of their think-aloud, and two concerned the thought graph.

%

\paragraph{Nudges prompted participants to reconsider their reasoning in the moment.}
Six of eight participants described nudges that led them to reconsider their reasoning or return to something they had overlooked. They used nudges to recheck AI output [FP4, FP5, FP7], revisit deferred ideas [FP4], or compare their actions with reasoning they had voiced earlier [FP7]. \boxreview{reviewgreen}{M1.1} \edit{FP7 said that nudges} \textit{``changed [their] next action with the AI.''}

%

\paragraph{Captured reasoning helped participants recover thoughts they would otherwise lose.}
\boxreview{reviewgreen}{M1.1} Four participants [FP1, FP2, FP3, FP7] valued that the prototype kept a record of their thinking: \textit{``it will record it, and it will remember it''} [FP3], since they could otherwise \textit{``forget it after a few seconds.''} The graphs helped them \textit{``catch back the original idea''} [FP3] and understand \textit{``the chain of thoughts that led [them] to write [a] particular text''} [FP1].

\paragraph{Monitoring reasoning coverage and identifying what remained to be developed.}
Participants also used the graph \textit{``to see if [they] missed anything or not''} [FP2], like \textit{``a mental checklist''} [FP8]. Instead of rereading the draft, they could see what they had already considered and decide what to explore next. FP6 also used the graphs to spot discrepancies between voiced plans and progress in the draft.

\subsubsection{Challenges}
\label{sec:challenges}

Despite these benefits, participants also identified several challenges in integrating real-time reasoning support into their writing process. These challenges included attending to feedback without losing their current train of thought, understanding where and why a nudge applied, and interpreting increasingly complex reasoning representations. Participants also wanted feedback that addressed a broader and more specific range of reasoning problems.

\textbf{(C1) Attending to feedback while maintaining writing flow.} Several participants described difficulty attending to feedback while maintaining their current train of thought [FP1, FP2, FP3, FP4, FP7]. Rather than engaging with feedback immediately, participants often preferred to finish their current thought or wait for a natural break. FP2 explained, \textit{``I just want to complete my ideas first,''} as attending to feedback while writing could be \textit{``actively bothering me''} and cause them to \textit{``miss my thoughts.''} Similarly, FP3 preferred keeping the thought graph in the background until needed, while FP7 sometimes delayed inspecting nudges until they could \textit{``finish what I'm saying.''} However, this experience was not universal: FP5 found the nudges \textit{``not distracting at all''} when they appeared \textit{``right when I was thinking.''} These contrasting experiences highlight the tension between surfacing feedback in real time and preserving users' ongoing reasoning.

\textbf{(C2) Timing and clarity of nudges.}
Five of eight participants [FP1, FP3, FP5, FP6, FP8] described cases where nudges arrived too late, missed important issues, or did not clearly identify what needed attention. FP3, for example, noted that some nudges appeared only after they had \textit{``already abandoned''} an idea or \textit{``already ended the paragraph.''} They also expected a warning when they \textit{``basically handed all the structure work to AI,''} but none appeared. Participants also wanted more specific feedback. FP6 wanted nudges to \textit{``directly tell me that this gap is missing,''} asking, \textit{``if it just tells me you're drifting apart, but where am I drifting apart?''} Together, these experiences show that participants sometimes struggled with whether a nudge identified the right issue, at the right time, and with enough specificity to be useful.

\textbf{(C3) Interpreting growing reasoning representations.}
All eight participants reported challenges in interpreting or navigating the generated reasoning representations [FP1--FP8]. As the graphs grew, participants found them increasingly difficult to inspect. FP2 described having \textit{``too many nodes on the screen,''} while FP5 explained, \textit{``I couldn't keep track of what I'm seeing.''} Participants also struggled with how reasoning was structured and connected to their writing. FP2 described the representation as \textit{``too linear,''} while FP3 found it difficult to determine \textit{``which segment of the nodes corresponds to which part of my writing.''} Several participants also questioned the distinction between the two graphs, with FP8 noting that they \textit{``didn't understand the need of two graphs.''} Together, these issues made the reasoning representations harder to interpret and use as participants' reasoning accumulated.

\textbf{(C4) Limited coverage and specificity of reasoning-gap feedback.}
Several participants wanted support for reasoning problems beyond the prototype's broad gap categories. This included more directed feedback on their interactions with AI and support for reasoning needs not captured by the existing nudges. During brainstorming, for example, FP6 described their reasoning as ``very messy'' and wanted help organizing those thoughts into a storyline. FP4 similarly wanted nudges that could ``urge me to go in another direction'' without directly providing an idea. These responses suggested that the initial gap categories did not cover the full range or specificity of reasoning support participants sought.

\subsection{Design Goals}

Based on the formative study, we derived four design goals (DG) for \tool{}. Our overarching objective is to help participants notice and reconsider lapses in their own reasoning as they write, without taking the reasoning over or pulling them out of their work. DG1 to DG3 concern how writers engage with nudges during writing, and DG4 concerns which lapses those nudges address.



\subsubsection{DG1: Preserving Participants' Flow while attending to Nudges}
\boxreview{reviewgreen}{M1.1} Real-time feedback during writing faced a timing conflict. Participants lost their train of thought when feedback arrived mid-composition (C1), \edit{yet when feedback waited for a natural break, participants had often moved on to another part of the task, which made it harder to act on (C2)}. Work on interruption timing shows that interruptions are less disruptive between subtasks than within one, because mental workload drops briefly at these boundaries~\cite{iqbal2007understanding}, but this holds only if the feedback still applies when it is finally read. The system should therefore monitor participants' reasoning continuously so that a lapse is caught as soon as it emerges, while letting participants decide when to read the resulting nudge and sparing them nudges they have already resolved.

\subsubsection{DG2: Enabling Participants to Judge Feedback against Their Own Intent}
Our formative study revealed that identifying a potential issue is insufficient if the system cannot clearly communicate where it occurs and why it warrants attention (C2). Participants rejected nudges that lacked concrete locations (e.g., asking \textit{``where am I drifting apart?''}) or when the underlying purpose of the feedback was ambiguous. To address this, \tool grounds every intervention in the user's exact context and provides the raw evidence from their think-aloud data directly within the nudge. Every system alert should be connected to a precise textual location in the draft or node in the graphs.

\subsubsection{DG3: Improving Graph Comprehension as Reasoning Accumulates}
An externalized record of reasoning helped participants recover earlier thoughts and take stock of what they had covered, but it lost this value as it grew: accumulating nodes became hard to read and hard to relate to the draft (\edit{C3}) \boxreview{reviewgreen}{M1.1}. A representation meant to reduce the effort of recalling one's own reasoning cannot itself demand close reading. The system should therefore keep the record legible at a glance as the session grows, and make clear how it relates to the draft and to the nudge being read.

\subsubsection{DG4: Extending the Detection Mechanism to Support Diverse Nudges}
Participants encountered lapses the three instrumented gaps did not cover, from delegating structural decisions to the assistant without being flagged for it (C2) to settling on a direction during brainstorming without considering alternatives (C4). To address these requests, and to make \tool{}'s reasoning support more comprehensive than the three gaps we had instrumented, we extended its detection mechanism to cover additional reasoning gaps. Broader coverage, however, means more nudges, and feedback arriving in greater volume without distinction risks the attentional cost that DG1 works to contain. \tool{} should therefore address a wider set of consequential lapses while keeping the resulting feedback organized enough for participants to attend to the dimensions that matter to them.

\section{\tool}

\begin{figure}[t]
    \centering
    \includegraphics[width=\linewidth]{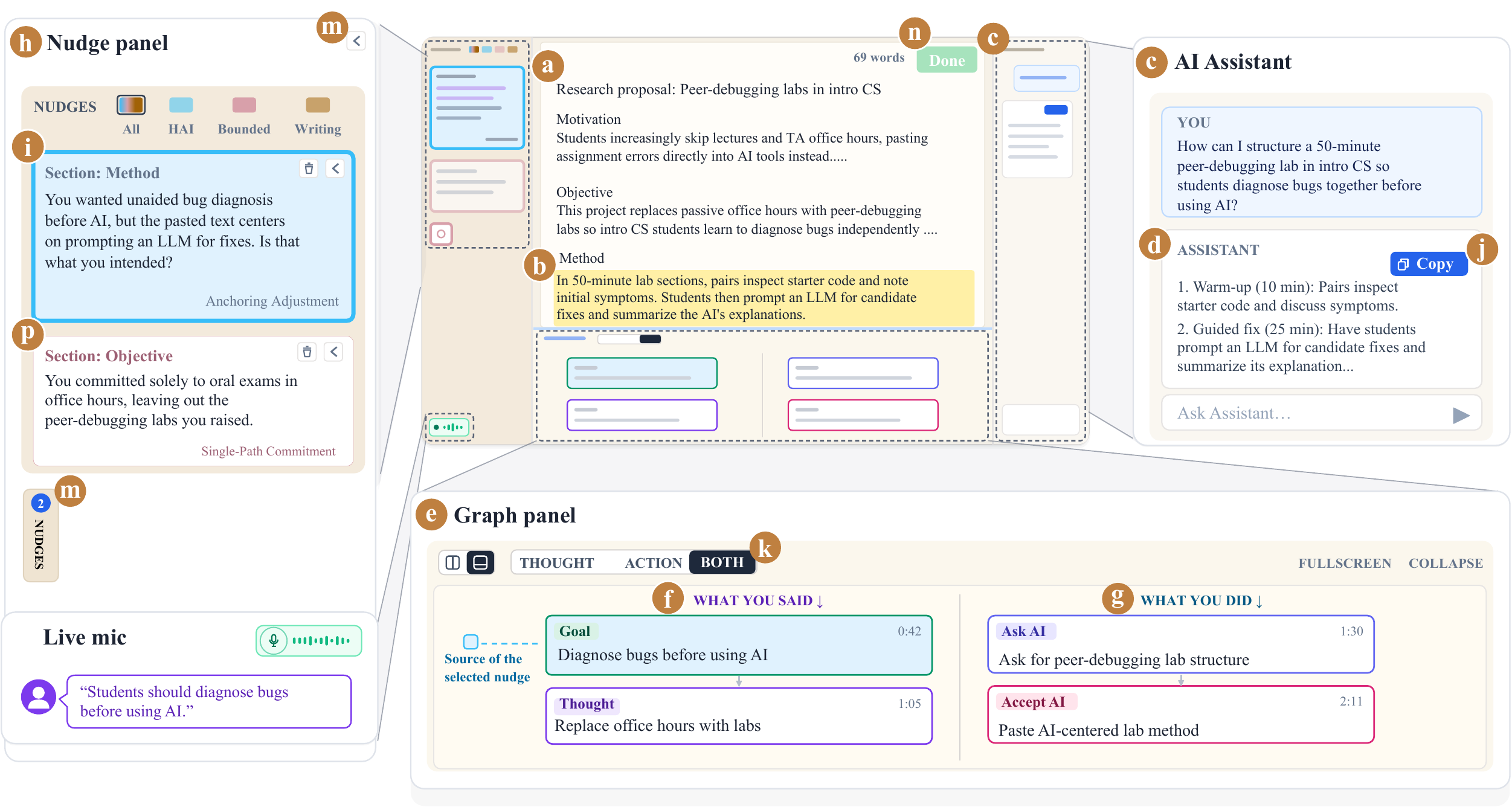}
    \caption{\boxreview{reviewgreen}{M1.4} \tool{} interface: the Editor (a–b), AI Assistant
    (c–d) \edit{with a Copy button (j)}, Graph panel showing
    thought and action traces (e–g), Nudge panel with
    section-linked feedback cards (h–i).}
    \label{fig:interface}

    \Description{Annotated Athena interface with a central
    proposal editor, nudge panel on the left, AI assistant
    on the right, and an enlarged graph panel below. Maya
    states that students should diagnose bugs before using
    AI, but pastes an assistant-generated method centered
    on asking an LLM for fixes. An Anchoring \& Adjustment
    card identifies this mismatch and links to the highlighted
    Method section. A Single-Path Commitment card recalls
    an overlooked alternative. The graph contrasts what
    Maya said with what she did. Controls support copying
    AI responses, switching graph views, and collapsing
    the nudge panel.}
\end{figure}

\boxreview{reviewgreen}{M1.4} In this section, we present \tool, a writing support system that observes \boxreview{reviewgreen}{M1.1} \edit{users' think-aloud, writing activity, and human--AI interactions} and surfaces a nudge when a reasoning gap persists.

\subsection{User Scenario and Walkthrough}
\label{sec:walkthrough}

\boxreview{reviewgreen}{M1.4}
\new{Consider Maya, a fourth-year PhD student in computer science who studies peer learning in programming courses.}
\new{As a teaching assistant, she has seen lectures and office hours empty out as students turn to AI tools.}
\new{Her university's teaching center has called for short proposals on institutional change in teaching, each with an objective, motivation, method, comparison condition, and evaluation criteria, including criteria for negative results, and she writes hers in \tool.\footnote{Maya is fictional; this walkthrough illustrates \tool{}'s workflow with think-aloud quotes (\faMicrophone), draft text (\faPen), prompts to the AI Assistant (\faCommentDots), and nudges (\faBell).}}

\new{\tool{} opens with an Editor (Figure~\ref{fig:interface} \cirfeat{brown}{a}), an AI Assistant (Figure~\ref{fig:interface} \cirfeat{brown}{c}), a Graph panel (Figure~\ref{fig:interface} \cirfeat{brown}{e}), and a Nudge panel (Figure~\ref{fig:interface} \cirfeat{brown}{h}).}
\new{Maya starts by thinking aloud about several directions: \quoteTA{Students skip lectures and office hours because ChatGPT answers faster. Maybe we turn office hours into brief oral check-ins, or redesign labs around AI-free peer debugging.}}
\new{Over the next three minutes she types a rough outline but narrows it to oral check-ins: \quoteEdit{Core intervention: mandatory 10-minute oral exams in office hours. Schedule TA slots weekly; grade students on explaining their own code.}}
\new{Meanwhile, \tool{} transcribes her speech, updates the thought (Figure~\ref{fig:interface} \cirfeat{brown}{f}) and action graphs (Figure~\ref{fig:interface} \cirfeat{brown}{g}), and holds back nudges while she types (DG1).}

\new{When Maya pauses, a Single-Path Commitment card linked to her outline appears in the Nudge panel (Figure~\ref{fig:interface} \cirfeat{brown}{p}): \quoteNudge{You committed solely to oral exams in office hours, leaving out the peer-debugging labs you raised. Weigh both options or explain your choice.}}
\new{She reads the card aloud and reconsiders: \quoteTA{Hmm\ldots{} it's right that I fixated on oral exams without comparing peer debugging. Peer-debugging labs actually fit better---one-on-one oral exams won't scale to three hundred students.}}
\new{She centers her outline on peer-debugging labs, adds a brief rationale, and \tool{} marks the card \textit{Resolved}.}

\new{To finish the Objective section without distraction, Maya hides the Nudge panel (Figure~\ref{fig:interface} \cirfeat{brown}{m}).}
\new{While it is hidden, nudges do not pop up over her writing; a counter on the collapsed strip shows how many are waiting (DG1).}
\new{Two minutes later, she reopens the panel and dismisses the waiting nudge, a reminder to specify sample size, because it belongs in the Method section.}
\new{She then plans the lab activity and states her core constraint aloud: \quoteTA{Pairs must diagnose the bug alone before touching AI, so they see where their mental model breaks down.}}
\new{For concrete steps, she asks the AI Assistant (Figure~\ref{fig:interface} \cirfeat{brown}{c}): \quotePrompt{How can I structure a 50-minute peer-debugging lab in an intro CS course so students diagnose bugs together before using AI?}}
\new{The assistant returns a long, polished reply (Figure~\ref{fig:interface} \cirfeat{brown}{d}).}
\new{Its first three lines sound promising, so Maya skims only those, says \quoteTA{Okay, that looks solid,} and copies the response using the Copy button (Figure~\ref{fig:interface} \cirfeat{brown}{j}) before pasting it into her draft.}
\new{Further down, however, the reply drops her constraint, turning the core exercise into prompting an LLM for candidate fixes and summarizing its explanations.}

\new{She keeps drafting, adding that pairs hand in the LLM's explanations. About a minute later, an Anchoring \& Adjustment card appears (Figure~\ref{fig:interface} \cirfeat{brown}{i}), contrasting her spoken intent with the pasted text (DG2): \quoteNudge{You wanted unaided bug diagnosis before AI, but the pasted text centers on prompting an LLM for fixes. Is that what you intended?}}
\new{Maya is surprised: \quoteTA{Whaaat\ldots{} oh shoot, the AI isn't doing what I said! I only read the first three lines. Let me refine the prompt and make sure it follows what I asked.}}
\new{Clicking the card's section link highlights the pasted passage. She switches to the Both view (Figure~\ref{fig:interface} \cirfeat{brown}{k}) in the Graph panel (Figure~\ref{fig:interface} \cirfeat{brown}{e}) to trace how it diverged from her constraint, deletes the AI-prompting steps, and sends a prompt that bars AI during diagnosis. This time she reads the full reply and rewrites the protocol in her own words.}

\new{Maya now checks the assistant's replies against what she said aloud. When she resolves a concern on her own, its card automatically turns gray to indicate resolution (DG1).}
\new{She also uses the thought graph (Figure~\ref{fig:interface} \cirfeat{brown}{f}) to weigh alternatives, and merged restatements keep it readable as the session grows (DG3).}
\new{She then writes a Method paragraph covering the lab workflow and the debugging logs she plans to collect.}

\new{When she pauses, a Requirement Coverage Drift card appears in the Nudge panel (Figure~\ref{fig:interface} \cirfeat{brown}{h}): \quoteNudge{Your method covers the lab workflow and logs, but the call requires a comparison condition and negative-result criteria. Specify your baseline and what would falsify your hypothesis.}}
\new{Maya recognizes the omission: \quoteTA{Oh\ldots I dropped the comparison condition and failure criteria while writing the lab steps. Glad it caught that!}}
\new{She adds a comparison with matched sections running traditional TA office hours and defines a negative result as no drop in unverified AI pastes or no gain on unaided debugging quizzes.}
\new{Before finishing, she filters the remaining cards by gap family to review open \WQgaps{} items (DG4). She then clicks Done (Figure~\ref{fig:interface} \cirfeat{brown}{n}) to complete the writing session.}

\begin{figure}[t]
    \centering
    \includegraphics[width=\linewidth]{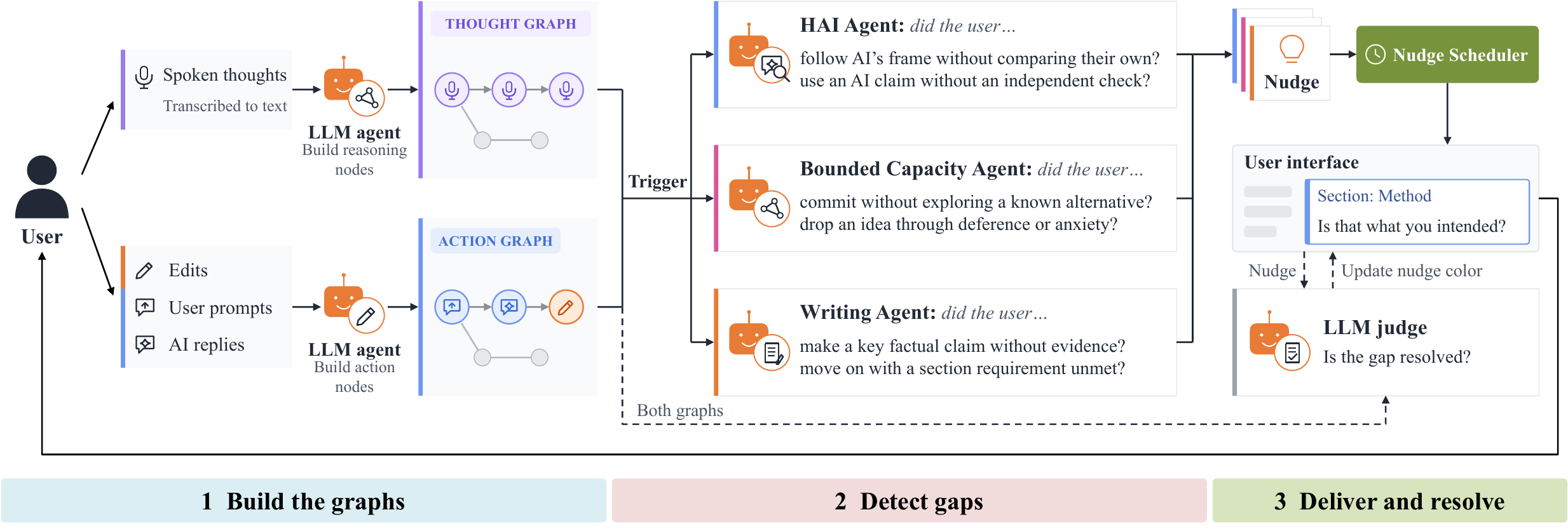}
    \caption{\boxreview{reviewgreen}{M1.4} The \tool{} pipeline. \edit{(1) Two LLM agents build thought and action graphs from think-aloud speech, writing, and AI interactions. (2) Triggers flag potential gaps, which the agent for each gap family assesses. (3) The Nudge Scheduler delivers confirmed gaps as nudges, and an LLM judge checks whether later activity resolves them.}}
    \label{fig:technical_pipeline}
        \Description{System pipeline with three stages. First,
    separate LLM agents transform transcribed speech into
    a thought graph and edits, prompts, and AI replies
    into an action graph. Second, triggers route potential
    gaps to agents for Human-AI Interaction, Bounded Capacity,
    or Writing, each assessing two gap types. Third, confirmed
    gaps pass through a scheduler to section-linked nudge
    cards. An LLM judge uses both graphs to assess whether
    subsequent activity resolves a gap and updates the
    card's color. Feedback arrows connect the interface
    with the writer's continuing activity.}
\end{figure}

\subsection{Reasoning Gaps Detected by \tool{}}
\label{sec:six-gaps}

\boxreview{reviewgreen}{M3.4} \edit{Formative participants encountered lapses that the three prototype gaps (Section~\ref{sec:gaps}) did not cover (C2, C4). \tool{} therefore detects six reasoning gaps in three families.}

\subsubsection{\new{Human--AI interaction (\HAIgaps) gaps.}}
\boxreview{reviewgreen}{M1.2} \new{These gaps arise when content from the assistant displaces or bypasses the writer's own judgment.} 

\emph{Anchoring \& Adjustment} \new{occurs when the draft follows the assistant's framing rather than the goal the writer stated aloud, without comparing the two or explaining the change. People adjust insufficiently from an initial reference point~\cite{tversky1974judgment}, and co-writing with a language model shifts what writers argue~\cite{jakesch2023cowriting}.} 

\emph{Verification Failure} \new{occurs when the writer keeps or builds on a factual claim from the assistant that warrants independent verification without checking its support. Here the signal is an absence: the writer's think-aloud contains no evaluation of the claim, such as questioning it or planning to check it. People defer to automated output even when it is incorrect~\cite{skitka1999does, kim2025fostering}.}

\subsubsection{\new{\BCgaps gaps.}}
\new{These gaps arise because a writer can keep only a few lines of thought active at once.} 

\emph{Single-Path Commitment} \new{occurs when the writer stays with one line of reasoning without weighing an alternative they have named aloud. People fixate on early solutions~\cite{jansson1991design} and escalate their commitment over time~\cite{Sleesman2019Pushing}, and generative tools encourage convergence on a first workable idea~\cite{wadinambiarachchi2024effects}.} 

\emph{Thought Abandonment} \new{occurs when the writer abandons a line of thought they voiced through deference or anxiety rather than a reasoned change of direction. Evaluating AI suggestions displaces writers' own ideation, often without their noticing~\cite{bhat2026reactive, park2026authorship}.} \edit{The prototype's premature closure is now covered by Requirement Coverage Drift.}

\subsubsection{\new{\WQgaps gaps.}}
\boxreview{reviewgreen}{M3.4} \new{These gaps arise where the draft diverges from what the task requires. We added both to broaden the prototype's coverage (C4).}

\emph{Ungrounded Claim} \new{occurs when the writer states a central, non-obvious factual claim with no source or supporting reasoning. An argument needs grounds that support its claims~\cite{toulmin1958uses}.} 

\emph{Requirement Coverage Drift} \new{occurs when the writer moves on from a section that omits one of its stated requirements, a documented failure of reasoning~\cite{graber2005diagnostic}. Automated feedback on text addresses such issues only when writers engage with it~\cite{koltovskaia2020student}. For both gaps, think-aloud adds when the writer moved on and whether a claim rests on something they consulted.}

\subsection{Reasoning Gap Detection Pipeline}
\label{sec:pipeline}

\boxreview{reviewgreen}{M1.4, M3.3} \edit{\tool{} turns a writing session into nudges in three steps (Figure~\ref{fig:technical_pipeline}): (1) it captures user activity and builds a representation of what the user says and does, (2) detects potential reasoning gaps in that representation, and (3) decides when to deliver feedback and whether the user has addressed it.}

\paragraph{Capturing user activity.}
\edit{During a session, \tool{} transcribes the user's think-aloud speech and records their writing activity. The Editor captures text insertions, deletions, and pasted passages (Figure~\ref{fig:interface} \cirfeat{brown}{a}); \tool{} records the user's prompts \cirfeat{brown}{c} and the AI Assistant's responses (Figure~\ref{fig:interface} \cirfeat{brown}{d}). These events are time-stamped so that user thoughts can be compared with subsequent writing and AI use.}

\paragraph{Building the thought and action graphs.}
\edit{Two LLM agents interpret these activity streams. The thought graph agent turns think-aloud utterances into typed nodes, such as goals, ideas, and beliefs (Figure~\ref{fig:interface} \cirfeat{brown}{f}). The action graph agent interprets writing moves and AI prompts and responses (Figure~\ref{fig:interface} \cirfeat{brown}{c} \cirfeat{brown}{g}). \tool{} groups nearby edits into one move until a boundary such as a typing pause, a paragraph change, or an AI interaction. The agent assigns each move a content summary, document section, and semantic attributes, such as whether it adds evidence or revises a claim. Edges record development, branching, and revisitation: for example, ``Try peer-debugging labs'' can lead to ``Have pairs compare initial bug hypotheses.''}

\boxreview{reviewgreen}{M3.2} \edit{Because formative participants found growing graphs hard to read (C3), the thought graph agent marks filler (e.g., ``Let me think'') and supporting elaborations, and rules remove these before graph insertion while keeping the nodes and signals relevant to gap detection (DG3). The agent also merges restatements: recent nodes in the same section become one when their content overlaps above a threshold (e.g., ``Compare peer-debugging labs with office hours'' and ``Compare office hours and peer-debugging labs''). For actions, rules ignore minor edits, and the action graph agent combines edits that express the same move, such as writing a sentence and then rephrasing it. The supplementary material provides the two agents' prompts and rules.\footnote{\url{https://figshare.com/s/e24a4743b7531cd17d98}}}

\paragraph{Detecting gaps.}
\label{sec:detection}

\begin{figure}[t]
    \centering
    \includegraphics[width=\linewidth]{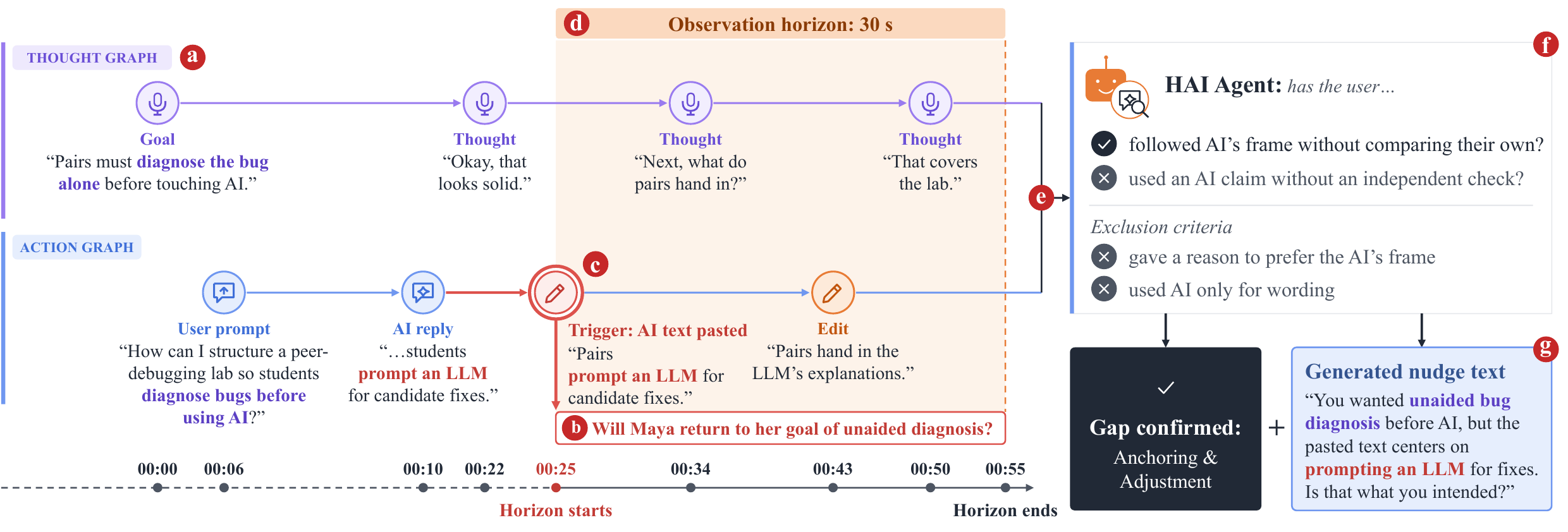}
    \caption{\boxreview{reviewgreen}{M1.4} \new{Detecting an Anchoring \& Adjustment gap in Maya's session. As nodes enter the graphs \cirfeat{red}{a}, Maya pastes text from the assistant \cirfeat{red}{c} that conflicts with her stated goal. An open obligation \cirfeat{red}{b} tracks whether she returns to that goal during the 30\,s observation horizon \cirfeat{red}{d}. Both graphs then go to the \HAIgaps agent \cirfeat{red}{e}, which applies its detection rules and exclusion criteria \cirfeat{red}{f} and outputs the confirmed gap and nudge text \cirfeat{red}{g}. Times are illustrative.}}
    \label{fig:detection}
\end{figure}

\boxreview{reviewgreen}{M3.3} \edit{Gap detection proceeds through three steps: identify a warning signal, observe subsequent activity when needed, and assess whether the concern persists. As new nodes enter the graphs (Figure~\ref{fig:detection} \cirfeat{red}{a}), \tool{} checks for \emph{triggers}. Most triggers are predefined rules that detect events such as when a user pastes an AI-generated response or moves to another section of the writing. For two gaps, Single-Path Commitment and Thought Abandonment, the trigger mechanism is LLM agents that examine the most recent thought and action nodes, together with the user's current goal and the branches explored under it. Depending on the gap type, a trigger either initiates an assessment or opens an \emph{obligation} (Figure~\ref{fig:detection} \cirfeat{red}{b}): a concern to monitor, not a confirmed lapse. For example, Maya says, ``Pairs must diagnose the bug alone before touching AI.'' She then asks the assistant how to structure the lab, and its reply has students prompt an LLM for fixes. She says, ``Okay, that looks solid,'' and pastes it into her draft (Figure~\ref{fig:detection} \cirfeat{red}{c}). \tool{} then monitors whether she returns to her goal.}

\boxreview{reviewgreen}{M3.3, M6} \edit{For gaps requiring further observation, \tool{} waits for a short period before assessing the obligation, which we call the \emph{observation horizon} (Figure~\ref{fig:detection} \cirfeat{red}{d}). Writers monitor and revise their own work as they compose~\cite{flower1981cognitive}, so they may correct a lapse without help. Flagging it too early would cause an unnecessary and disruptive interruption~\cite{iqbal2007understanding}. The length of the horizon depends on the gap, and we calibrated it through our formative and pilot studies.} \new{In the walkthrough example, \tool{} waits 30\,s after Maya pastes the assistant's text. During this time, she adds that pairs hand in the LLM's explanations, but does not return to her goal of having them diagnose the bug alone first.}

\edit{When the gap-specific assessment conditions are met, \tool{} invokes the agent for the relevant family and supplies the relevant thought and action nodes (Figure~\ref{fig:detection} \cirfeat{red}{e}), together with the graph context that prompted the trigger. The agent applies the detection rules and exclusion criteria (Figure~\ref{fig:detection} \cirfeat{red}{f}) in its system prompt to determine whether the concern warrants a nudge. }

\boxreview{reviewgreen}{M3.3} \edit{Each family has one agent whose prompt specifies the conditions for its two gaps. The \HAIgaps agent checks whether an AI frame displaces the user's stated frame without comparison, or an AI claim is used without independent verification. The \BCgaps agent checks whether commitment leaves a known alternative unexplored, or the user gives up an earlier idea through deference or anxiety rather than a reasoned change. The \WQgaps agent checks whether a key factual claim lacks supporting evidence, or a section requirement remains unmet after the user moves on.}

\boxreview{reviewgreen}{M6} \edit{Each prompt includes exclusion criteria to reduce false positives. For example, the agent does not flag Anchoring \& Adjustment when the user gives a reason to prefer the AI's frame or uses AI only for wording. If the agent confirms one of its family's two gaps, it outputs the confirmed gap and the nudge text (Figure~\ref{fig:detection} \cirfeat{red}{g}), which names the relevant content from the thought and action nodes.} \edit{Appendix~\ref{app:detection} lists the triggers, observation horizons, recovery conditions, and scheduler settings. The full detection instructions appear in the supplementary material.\footnote{\url{https://figshare.com/s/e24a4743b7531cd17d98}}}

\paragraph{Delivering Nudges.}
\label{sec:delivery}
\edit{\tool{} separates detection from delivery to avoid interrupting ongoing writing (DG1). The Nudge Scheduler (Figure~\ref{fig:technical_pipeline}) spaces nudges apart, limits how many appear, and shows one at a time while the rest wait in a queue; Appendix~\ref{app:scheduler} gives each limit and its rationale. The Nudge panel then presents a card, colored by gap family and linked to the relevant document section (Figure~\ref{fig:interface} \cirfeat{brown}{h}) (DG2).}

\paragraph{Resolving Nudges.}
\boxreview{reviewgreen}{M3.3} After delivery, \edit{an LLM judge uses both graphs to compare} the user's later activity with the gap's resolved condition. \edit{For example, in Anchoring \& Adjustment, this means comparing the AI's frame with their own goal, revising away from it, or explaining why it is the better direction.} The judge marks the gap resolved when the issue is addressed, whether or not the user has read the card\new{, and the card turns gray}.

\subsection{Design Considerations }
\label{sec:design-considerations}

\boxreview{reviewgreen}{M3.2}
\new{Two considerations shaped how \tool{} represents a writing session and
assesses potential gaps.}

\paragraph{\new{Visualizing the thought process.}}
\new{Reasoning gaps often span the whole session: an idea voiced early may be
dropped or contradicted much later. \tool{} therefore needs a representation
that keeps earlier ideas available and records how they develop, branch, or
are abandoned. We use a graph that is updated incrementally and merges
restatements, so it stays compact as the session grows, whereas a transcript
or running summary would lose these relationships. This lets \tool{} compare
an earlier idea with later reasoning and actions, and follows HCI systems that
externalize ideas and their relationships as nodes and
links~\cite{jiang2023graphologue, suh2023sensecape, zhang2023visar}.}

\paragraph{\new{Separating what writers say from what they do.}}
\new{Many gaps are a mismatch between stated intentions and observed actions.
\tool{} keeps the two in separate graphs so this distinction is preserved.
Detectors can then compare across graphs, such as an alternative that appears
in the thought graph but has no counterpart in the action graph, and inspect
evidence within one, such as a factual claim in the draft.}



\subsection{Implementation}
\label{sec:implementation}

\edit{\tool{} uses a Next.js (React) frontend and a Python FastAPI backend. Whisper (\texttt{whisper-large-v3-turbo}, via Groq) transcribes think-aloud speech. Gemini~2.5 Pro supports thought-graph construction, gap assessment, and resolution; Gemini~2.5 Flash supports action-graph construction and the bounded-capacity opener. Rules handle timing, scheduling, and most triggers.}

\subsection{Technical Evaluation}
\label{sec:technical-evaluation}


\edit{Before pilots, we ran an input-stream ablation and tested \tool{} on simulated sessions with planted gaps and controls~\cite{park2022socialsimulacra,xiang2024simuser}.}

\paragraph{\edit{Simulated sessions.}}
\edit{We generated 30 simulated 20-minute proposal-writing sessions with
Gemini~2.5~Pro agents. }

\new {Because writers differ in how they
collaborate with AI~\cite{lee2022coauthor}, we defined ten writer profiles
(e.g., careful planners, reflective explorers, skeptical revisers) that varied
in think-aloud verbosity and reliance on the assistant, and paired them with
ten proposal topics. Each session contained 12 planted gap episodes (two per
gap type) and 12 matched control episodes, yielding 720 episodes (360 gaps and
360 controls). Following behavioral testing practice~\cite{ribeiro2020checklist},
each control presented the same temptation as its paired gap, but the writer
reasoned soundly, for example by comparing alternative methods or checking a
claim independently.}

Two annotators verified that each episode exhibited its intended label,
working in batches of 10\% of the items. After each batch, they computed
Cohen's $\kappa$, discussed disagreements, and refined the rubric (provided in
the supplementary material) until \edit{they reached}
$\kappa = 0.82$ agreement.
The annotators then divided the remaining items and re-checked earlier labels
against the final rubric.

\paragraph{\edit{Results.}}
\tool{} detected 253 of the 360 planted gaps (recall 70.3\%) with a
precision of 61.3\% (F1 = 0.655; Table~\ref{tab:technical-evaluation}; \new{see Appendix~\ref{app:technical-evaluation}}). In 355 of the 360 matched control episodes, \tool{} delivered no nudge of the corresponding gap type (specificity 98.6\%), yielding a balanced accuracy of 84.4\%. Recall was highest for Single-Path Commitment (98.3\%) and
Requirement Coverage Drift (95.0\%), and lowest for Anchoring \& Adjustment
(48.3\%) and Verification Failure (46.7\%), where about half of the planted
gaps went undetected.
\begin{table*}[t]
\caption{\new{Reasoning-gap detection in the simulated sessions (360 planted gaps,
360 matched controls). \emph{Both}: think-aloud and writing activity;
\emph{Act.}: action graph only; \emph{Th.}: thought graph only. Arrows mark
values higher ($\textcolor{green!60!black}{\boldsymbol{\uparrow}}$) or lower
($\textcolor{red!80!black}{\boldsymbol{\downarrow}}$) than \emph{Both}.
\textemdash{}: no nudges displayed.}}
\label{tab:technical-evaluation}
\centering
\setlength{\tabcolsep}{5pt}
\begin{tabular}{@{}l rrr rrr rrr@{}}
\toprule
 & \multicolumn{3}{c}{\textbf{Recall (\%)}}
 & \multicolumn{3}{c}{\textbf{Precision (\%)}}
 & \multicolumn{3}{c}{\textbf{F1}} \\
\cmidrule(lr){2-4} \cmidrule(lr){5-7} \cmidrule(l){8-10}
\textbf{Reasoning gap} & Both & Act. & Th. & Both & Act. & Th. & Both & Act. & Th. \\
\midrule
Single-Path Commitment     & 98.3 & 76.7\,$\textcolor{red!80!black}{\boldsymbol{\downarrow}}$ & 15.0\,$\textcolor{red!80!black}{\boldsymbol{\downarrow}}$ & 76.6 & 82.1\,$\textcolor{green!60!black}{\boldsymbol{\uparrow}}$ & 100.0\,$\textcolor{green!60!black}{\boldsymbol{\uparrow}}$ & .861 & .793\,$\textcolor{red!80!black}{\boldsymbol{\downarrow}}$ & .261\,$\textcolor{red!80!black}{\boldsymbol{\downarrow}}$ \\
Thought Abandonment        & 81.7 & 0.0\,$\textcolor{red!80!black}{\boldsymbol{\downarrow}}$  & 3.3\,$\textcolor{red!80!black}{\boldsymbol{\downarrow}}$  & 51.0 & \textemdash & 100.0\,$\textcolor{green!60!black}{\boldsymbol{\uparrow}}$ & .628 & .000\,$\textcolor{red!80!black}{\boldsymbol{\downarrow}}$ & .065\,$\textcolor{red!80!black}{\boldsymbol{\downarrow}}$ \\
Anchoring \& Adjustment       & 48.3 & 45.0\,$\textcolor{red!80!black}{\boldsymbol{\downarrow}}$ & 0.0\,$\textcolor{red!80!black}{\boldsymbol{\downarrow}}$  & 53.7 & 64.3\,$\textcolor{green!60!black}{\boldsymbol{\uparrow}}$ & \textemdash & .509 & .529\,$\textcolor{green!60!black}{\boldsymbol{\uparrow}}$ & .000\,$\textcolor{red!80!black}{\boldsymbol{\downarrow}}$ \\
Verification Failure       & 46.7 & 36.7\,$\textcolor{red!80!black}{\boldsymbol{\downarrow}}$ & 0.0\,$\textcolor{red!80!black}{\boldsymbol{\downarrow}}$  & 47.5 & 37.3\,$\textcolor{red!80!black}{\boldsymbol{\downarrow}}$ & \textemdash & .471 & .370\,$\textcolor{red!80!black}{\boldsymbol{\downarrow}}$ & .000\,$\textcolor{red!80!black}{\boldsymbol{\downarrow}}$ \\
Requirement Coverage Drift & 95.0 & 81.7\,$\textcolor{red!80!black}{\boldsymbol{\downarrow}}$ & 0.0\,$\textcolor{red!80!black}{\boldsymbol{\downarrow}}$  & 75.0 & 32.2\,$\textcolor{red!80!black}{\boldsymbol{\downarrow}}$ & \textemdash & .838 & .462\,$\textcolor{red!80!black}{\boldsymbol{\downarrow}}$ & .000\,$\textcolor{red!80!black}{\boldsymbol{\downarrow}}$ \\
Ungrounded Claim           & 51.7 & 58.3\,$\textcolor{green!60!black}{\boldsymbol{\uparrow}}$ & 0.0\,$\textcolor{red!80!black}{\boldsymbol{\downarrow}}$  & 60.8 & 38.5\,$\textcolor{red!80!black}{\boldsymbol{\downarrow}}$ & \textemdash & .559 & .464\,$\textcolor{red!80!black}{\boldsymbol{\downarrow}}$ & .000\,$\textcolor{red!80!black}{\boldsymbol{\downarrow}}$ \\
\midrule
\textbf{Overall}           & 70.3 & 49.7\,$\textcolor{red!80!black}{\boldsymbol{\downarrow}}$ & 3.1\,$\textcolor{red!80!black}{\boldsymbol{\downarrow}}$  & 61.3 & 44.8\,$\textcolor{red!80!black}{\boldsymbol{\downarrow}}$ & 100.0\,$\textcolor{green!60!black}{\boldsymbol{\uparrow}}$ & .655 & .471\,$\textcolor{red!80!black}{\boldsymbol{\downarrow}}$ & .059\,$\textcolor{red!80!black}{\boldsymbol{\downarrow}}$ \\
\bottomrule
\end{tabular}
\end{table*}

\paragraph{\new{Contributions of Think-Aloud and Writing Activity}}
\label{sec:ablation-study}

\boxreview{reviewgreen}{M7, M8} To examine what each input stream contributes, we reran the simulated
sessions with two ablated conditions: \emph{action graph only}, which removes
think-aloud audio, and \emph{thought graph only}, which removes editor text
actions (Table~\ref{tab:technical-evaluation}). Without think-aloud, overall F1
fell from 0.655 to 0.471, and \tool{} detected none of the Thought Abandonment
gaps. Precision for Requirement Coverage Drift also dropped, from 75.0\% to
32.2\%. Without writing activity, \tool{} raised nudges for only two gap types
and detected 3.1\% of planted gaps (F1 = 0.059); its 100\% precision reflects
this small set of nudges.

\boxreview{reviewgreen}{M1.3, M7, M8} \edit{Combining both input streams yielded the highest overall F1 score, although their contributions varied by gap type. These results concern detection in simulated sessions, not effects on writers' reasoning.}
\section{Evaluation Study}

\subsection{Methodology}

\subsubsection{\new{Study Design}}
\boxreview{reviewgreen}{M1.3, M8} \new{We chose a single-condition exploratory study because our research
questions concern how writers engage with divergence-based nudges. Comparative
testing can be premature for new interaction
techniques~\cite{greenberg2008usability}, and a fair comparison needs systems
that support the task in comparable ways~\cite{olsen2007evaluating}; \edit{few
existing assistants work from verbalized reasoning}. Following recent writing
systems~\cite{shen2026texterial,liu2026crafting}, we examine how participants
used the nudges rather than whether \tool{} outperforms other tools.}

\subsubsection{Participants}

We recruited 14 \boxreview{reviewgreen}{M9.1} \edit{student researchers} (5 female, 8 male, 1 non-binary) from a range of disciplines through a university mailing list. Participants were required to have prior academic research experience, including experience with research writing. \edit{Nine participants were doctoral students. The other five, two master's students and three undergraduates, had worked in research labs and published papers.} \edit{Participants were} aged 19--33 with an average of 25.5 years ($SD=3.8$). Eight came from computer science, with one participant each from data science, computational neuroscience, human-technology interaction, psychology, Slavic languages and literature, and accounting. All participants reported using generative AI tools in their daily work\edit{, as ``always'' (6), ``often'' (6), or ``sometimes'' (2).} \boxreview{reviewgreen}{M1.1, M9.1} \new{We refer to them as P4 to P17, since P1 to P3 took part in the pilot sessions.}

\subsubsection{Task Materials}
\label{sec:task-materials}
We asked each participant to write a research proposal of approximately two pages. Because novelty and feasibility are hard to judge outside one's own field, we gave each participant a \emph{topic direction} in their own research area, adapted from real research solicitations, including NIH and NSF calls. Two authors reviewed whether each direction was tractable in two pages. All participants addressed the same seven components in the same order, derived from sections that recur across the proposal guidelines of major funding agencies: \emph{objective}, \emph{motivation}, \emph{significance}, \emph{novelty}, \emph{tasks}, \emph{data or experiment plan}, and \emph{analysis and expected results}.  Full definitions and the topic directions are in the supplementary material. \boxreview{reviewgreen}{M9.2}
\edit{A researcher remained on Zoom throughout the task to monitor participants' activity and would intervene to prevent the use of search engines, papers, or external AI; participants could freely use \tool{}'s integrated assistant.} \edit{While participants could query the assistant on claims and references, its responses were not an independent check; given the lack of outside sources, stating that a claim needed verification also counted as acting on a nudge.}


\begin{figure}
    \centering
    \includegraphics[width=\linewidth]{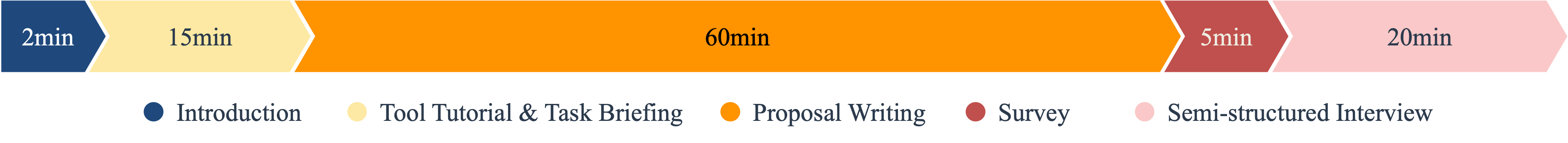}
    \caption{Study Procedure Overview}
    \label{fig:study_procedure}

    \Description{Horizontal timeline showing five consecutive
    study activities: a 2-minute introduction, 15-minute tool
    tutorial and task briefing, 60-minute proposal-writing
    task, 5-minute survey, and 20-minute semi-structured
    interview. Colored arrow-shaped segments distinguish
    the activities, with proposal writing occupying the
    largest portion.}
\end{figure}

\subsubsection{Study Procedure}
Each participant completed an individual two-hour remote session over Zoom (Figure~\ref{fig:study_procedure}). 
\boxreview{reviewgreen}{M9.1} \edit{We refined the protocol through three pilot sessions (P1 to P3), which we also used to calibrate \tool{}'s hyperparameters; we excluded these sessions from the analysis.} The study was approved by our institution's \edit{Institutional Review Board (IRB)} \boxreview{reviewgreen}{M1.1}, and all participants gave informed consent. The researcher demonstrated \tool{}'s features without suggesting a sequence, to avoid biasing participants' strategies, then explained the think-aloud protocol and had participants practice it on a short warm-up exercise. Participants wrote their proposals with a soft 60-minute limit, using the AI assistant as they normally would. Afterward, they completed a survey with the System Usability Scale (SUS)~\cite{sauro2011sus} and questions about \tool{}'s perceived impact on their reasoning, followed by a 20-minute semi-structured interview. \boxreview{reviewgreen}{M9.2} \edit{The full survey items and the interview protocol are} in the supplementary material.

\subsubsection{Measures}

We recorded participants' writing activity, think-aloud verbalizations, \new{webcam video,} and interactions with the integrated AI assistant\edit{.} For each nudge, we recorded \boxreview{reviewgreen}{M9.3} \edit{its read status and response outcome}, and when any action occurred. Self-report measures came from the survey and interviews.

\subsection{Analysis}

\subsubsection{Interaction and Nudge Analysis}

 Three researchers annotated the study recordings using a custom-made video annotator tool. They captured the timing and duration of participants' major activities: proposal writing, think-aloud verbalization, brainstorming, interactions with the AI assistant, and inspection of the thought graph. For each nudge, they first coded whether the participant read it. \boxreview{reviewgreen}{M9.3} \new{Using synchronized webcam video, screen recording, and audio, they coded a nudge as read when the participant hovered over it and read it aloud or kept their gaze on it. We resolved ambiguous cases in the post-task interview.} \boxreview{reviewgreen}{M9.3} \edit{Annotators then assigned each nudge a response outcome, chosen from four codes: \emph{acted}, where the participant took up the nudge verbally, through edits to the proposal, or both; \emph{ignored}, where they read it—or dismissed it unopened—without follow-up action; \emph{missed}, where the nudge window closed before they could act on it; and \emph{grayed out}, where \tool{} automatically marked the nudge as resolved without the participant addressing it. Because read status and response outcome were coded independently across all 265 nudges, a read nudge could still end as \emph{missed} (2) or \emph{grayed out} (7), while \emph{ignored} (46) includes 3 unread dismissals.}

\new{\subsubsection{Reasoning Change Analysis}\label{sec:reasoning-change}
 \boxreview{reviewgreen}{M9.3} Two annotators independently coded whether each of the 140 acted-on nudges changed the participant's reasoning (Cohen's $\kappa = 0.90$) and resolved differences through discussion. They inductively open-coded changes visible in the participant's later verbalizations, assistant use, and edits, such as narrowing a claim (P15 changed ``lossless'' communication to ``minimal loss''). Responses that did not justify, revise, or reconsider a choice, such as forwarding the nudge to the assistant and adopting its answer, counted as \emph{acted} but not as a reasoning change.}

\subsubsection{Interview Analysis}
All interviews were transcribed and de-identified before analysis. Two researchers independently open-coded \edit{all} 14 interviews. Over two meetings, they \boxreview{reviewgreen}{M9.4} \edit{engaged in collaborative reflection to compare interpretations, examine how their perspectives as the designers of \tool{} shaped their reading of the data, and refine an evolving set of candidate codes, which they then applied iteratively across all transcripts. The} researchers conducted a reflexive thematic analysis~\cite{braun2006using} to identify how participants perceived and responded to \tool{}'s support for reasoning. The \edit{final codes and themes are} available in our supplementary material.

\section{Results}

Drawing on interaction logs, video annotations, and the post-task survey and interviews, we report how participants used \tool{} and how it shaped their reasoning.

\paragraph{\new{Gap detection accuracy}}
\label{sec:accuracy}

\new{ To check whether \tool{} flagged real reasoning gaps, human reviewers
annotated the records of all 265 nudges delivered across the 14 sessions, covering both flagged and missed gaps. Of the
flagged gaps, 238 were valid and 25 were false positives, and reviewers
found 2 gaps the system missed, giving a pooled recall of 99.2\%, a precision
of 90.5\%, and an F1 of 0.946 (Table~\ref{tab:human-annotation}). Recall is
relative to the gaps reviewers recorded; we do not report overall accuracy
because the continuous writing task has no well-defined set of negative
cases. Across the six gap types, recall ranged from 97.4\% to 100.0\%, and precision was at least 94.3\% for four types and 85.7\% for Thought Abandonment. Most false positives (19 of 25) came from Single-Path
Commitment (84.0\% precision), the most frequently
raised category (119 of 265 records), which sometimes flagged ordinary
exploration, deliberate narrowing, or alternatives the participant had already
addressed. The two missed gaps were recorded under Anchoring \& Adjustment and Requirement Coverage Drift.}

\begin{table}[t]
\caption{\new{Reasoning gap detection for the 265 nudges delivered in the 14 user-study sessions.}}
\label{tab:human-annotation}
\Description{Detection results for the 265 nudges delivered across 14 user-study sessions.
Rows list six reasoning-gap types and
overall results. Columns report true positives, false
positives, false negatives, recall, precision, and F1.
Totals are 238 true positives, 25 false positives, and
2 false negatives, yielding 99.2\% recall, 90.5\% precision,
and F1 of 0.946. Single-Path Commitment accounts for
19 of the 25 false positives. Verification Failure and
Ungrounded Claim each have 100\% precision and recall
in the recorded annotations.}
\centering
\small
\setlength{\tabcolsep}{4.5pt}
\begin{tabular}{@{}l rrr rrr@{}}
\toprule
 & \multicolumn{3}{c}{\textbf{Counts}} & \multicolumn{3}{c}{\textbf{Metrics}} \\
\cmidrule(lr){2-4} \cmidrule(l){5-7}
\textbf{Reasoning gap} & TP & FP & FN & Rec.\ (\%) & Prec.\ (\%) & F1 \\
\midrule
Single-Path Commitment     & 100 & 19 & 0 & 100.0 &  84.0 & .913 \\
Thought Abandonment        &  12 &  2 & 0 & 100.0 &  85.7 & .923 \\
Anchoring \& Adjustment       &  38 &  1 & 1 &  97.4 &  97.4 & .974 \\
Verification Failure       &  13 &  0 & 0 & 100.0 & 100.0 & 1.000 \\
Requirement Coverage Drift &  50 &  3 & 1 &  98.0 &  94.3 & .962 \\
Ungrounded Claim           &  25 &  0 & 0 & 100.0 & 100.0 & 1.000 \\
\midrule
\textbf{Overall}           & 238 & 25 & 2 &  99.2 &  90.5 & .946 \\
\bottomrule
\end{tabular}
\end{table}




\subsection{RQ1: How did participants react to the nudges?}
\label{sec:rq1}

We ran 14 sessions with \tool{}, which lasted 62.1 minutes on average
($SD = 8.7$, median 61.7).

\subsubsection{Participants attended to most nudges and acted on most of those}
\label{sec:rq1-engagement}

\begin{figure}  
\centering  
\includegraphics[width=1\linewidth]{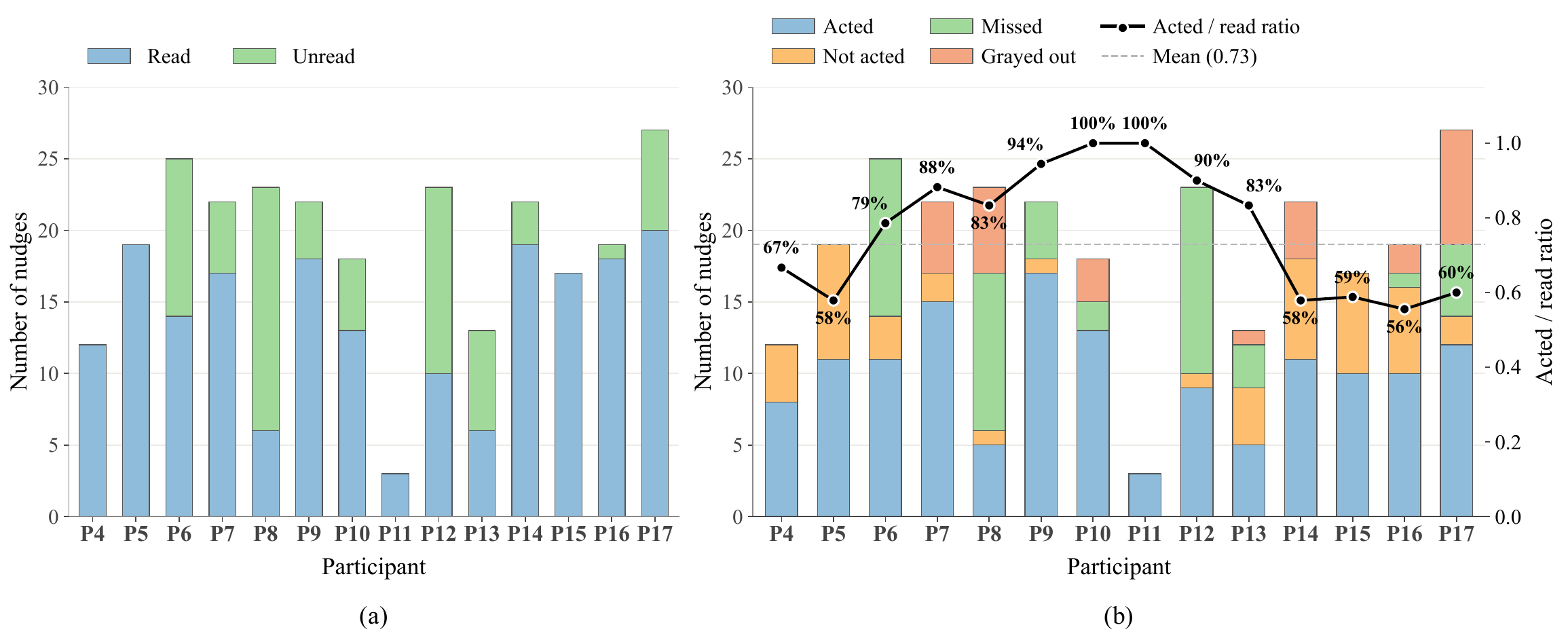}    \caption{Participant-level nudge engagement: (a) nudges categorized as \emph{Read} or \emph{Unread}; (b) response outcomes and participants’ $\text{Acted}/\text{Read}$ ratios (black), with a pooled mean of 0.73}    
\label{fig:nudge-status}
\Description{Two charts compare nudge engagement across
participants P4--P17. Panel (a) uses stacked bars to divide
each participant's delivered nudges into read and unread.
Panel (b) divides nudges into acted on, not acted on, missed,
and grayed out. A black line shows the proportion of read
nudges acted on, ranging from 56\% to 100\%, and a dashed
line marks the pooled proportion of 73\%. Read counts vary
substantially across participants, while most participants
act on a majority of the nudges they read.}
\end{figure}

\tool{} delivered 265 nudges across the 14 sessions, 18.9 per participant on average ($SD = 6.2$, median 20.5). Participants read 192 of them, a pooled read rate of 72\%; averaged over participants, the rate was 76\% ($SD = 24$). Reading varied widely across participants, from a quarter of the nudges delivered to all of them (Figure~\ref{fig:nudge-status}a). \boxreview{reviewgreen}{M9.3} \edit{Of the 192 read nudges, participants acted on 140 (73\%) and ignored 43 (the remaining 9 closed as missed [2] or grayed out [7] before action);} \new{of the 73 unread nudges, 48 (66\%) were missed, 22 (30\%) were grayed out automatically, and 3 (4\%) were dismissed unopened (counted under \emph{Ignored} in Table~\ref{tab:nudge_types_numbers}).} Overall, 53\% of delivered nudges led to an observable response. Response rates varied less across participants than read rates did (Figure~\ref{fig:nudge-status}b): the more common obstacle was noticing a nudge rather than judging it not worth taking up.

\subsubsection{Early stages drew the most nudges and the most action}
\label{sec:rq1-stages}

Participants worked in three stages: brainstorming, where they explored ideas, produced an outline or checklist, and thought aloud the most; drafting, which took the largest share of session time; and revision, where they reviewed their draft against the requirements. \boxreview{reviewgreen}{M9.2} \new{Participants varied in how they combined thinking aloud and typing: some often spoke while typing, while others paused for a few seconds to type before speaking again. Each participant used both patterns at different points in the session.} Participants could hide and reopen the nudge panel, and returned to it throughout the session.


\begin{figure}[ht]
\centering  
\includegraphics[width=1\linewidth]{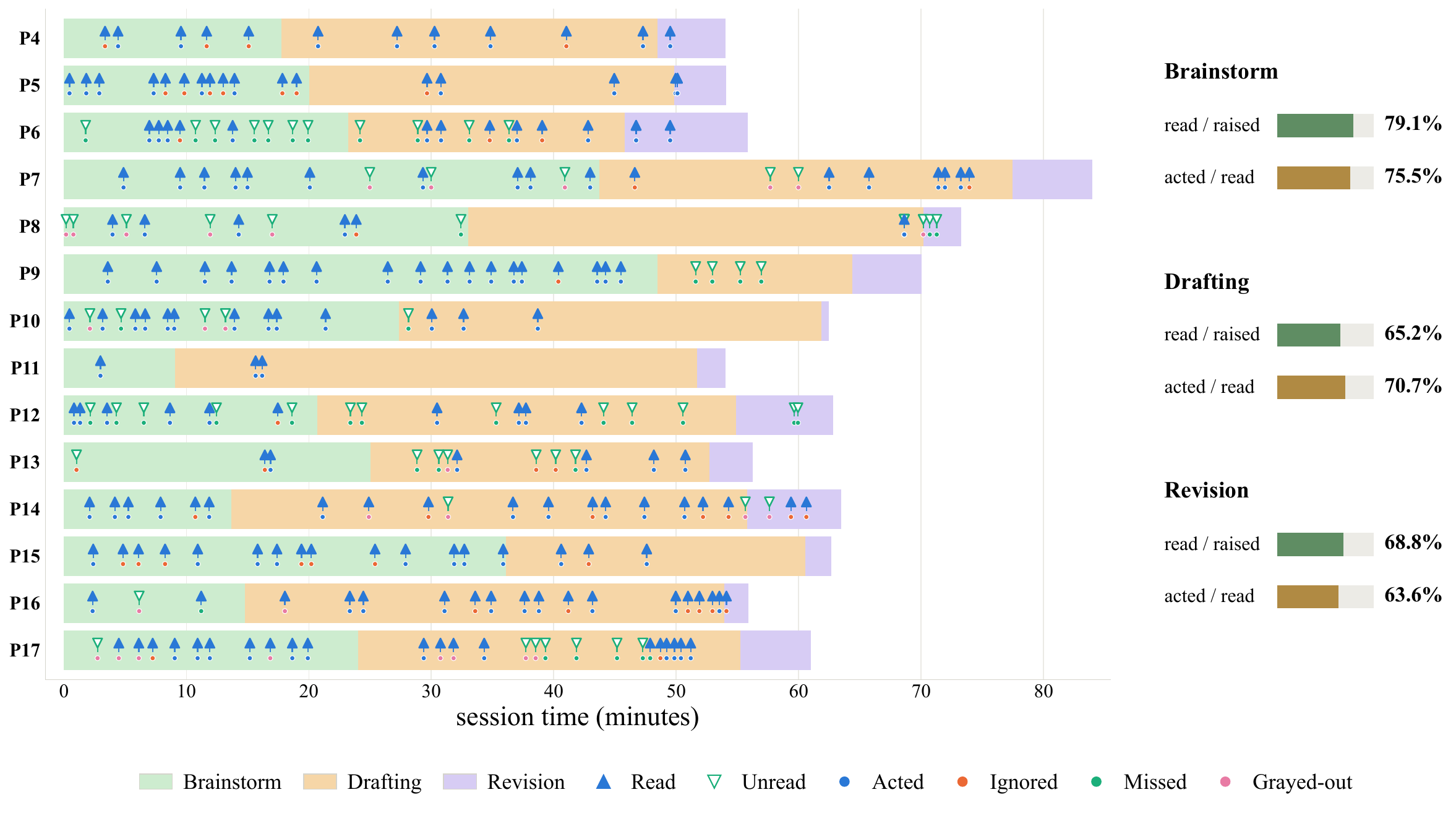}    
\caption{Temporal distribution of nudges across 14 participant sessions. Shaded bands indicate work stages; triangles show whether nudges were \emph{Read} ($\blacktriangle$) or \emph{Unread} ($\triangledown$), and colored circles show outcomes (\emph{Acted}, \emph{Ignored}, \emph{Missed}, or \emph{Grayed-out}).
} 
\label{fig:nudge-raster}
\Description{Session timelines for participants P4--P17,
with elapsed minutes on the horizontal axis. Background
bands identify brainstorming, drafting, and revision.
Upward triangles mark read nudges, downward triangles
mark unread nudges, and colored dots distinguish acted-on,
ignored, missed, and grayed-out outcomes. Summary bars
show that participants read 79.1\% of brainstorming nudges,
65.2\% of drafting nudges, and 68.8\% of revision nudges.
Among read nudges, action rates decrease across these
stages from 75.5\% to 70.7\% to 63.6\%.}
\end{figure}

Half of all nudges were raised during brainstorming (134, 50.6\%), slightly more than during drafting (115, 43.4\%) and revision (16, 6.0\%) combined, even though drafting took the most time. Participants also read a larger share of brainstorming nudges than of later ones, and the share of read nudges they acted on declined across the three stages, from 75.5\% to 63.6\% (Figure~\ref{fig:nudge-raster}). They took up nudges most readily while their plan was still open. \boxreview{reviewgreen}{M1.4} \new{Participants also consulted the thought graph: 13 of 14 inspected it during the task (median 3 inspections per session, about 7\% of task time), mostly while brainstorming (28 of 45 inspections) and mostly to check or recall what they had said earlier (31 of 45).}

\begin{table*}[t]
\centering
\caption{Six reasoning gaps across three families\edit{: Bounded Capacity (committing to one line of thought, or leaving one undeveloped), HAI (following the assistant's framing, or accepting its claims unchecked), and Writing (unsupported claims, or unaddressed requirements). For each gap, the table shows} nudges delivered and read, final outcomes, and the dominant reasoning change following acted-on nudges. \edit{Read status and outcomes are coded independently: \emph{Missed} and \emph{Grayed out} include 2 and 7 read nudges, respectively, and \emph{Ignored} includes 3 unread dismissals.}}
\label{tab:nudge_types_numbers}
\small
\resizebox{\textwidth}{!}{%
\begin{tabular}{@{}l p{0.21\linewidth} p{0.20\linewidth} rrrrrr@{}}
\toprule
Reasoning gap & Definition & Impact on reasoning & Nudges & Read & Acted & Ignored & Missed & Grayed out \\
\midrule
\rowcolor{gapPink!28}
\multicolumn{3}{@{}l}{\textit{\BCgaps}}                                                          & 133 & 106 &  80 & 23 & 14 & 16 \\
\quad Single-Path Commitment     & Converged on one option too early, without weighing alternatives             & Justified or revised a choice already made                    & 119 &  95 &  72 & 20 & 11 & 16 \\
\quad Thought Abandonment        & Dropped a promising line of thought before developing it                     & Resumed a dropped thread; caught drift                        &  14 &  11 &   8 &  3 &  3 &  0 \\
\addlinespace
\rowcolor{gapBlue!40}
\multicolumn{3}{@{}l}{\textit{\HAIgaps}}                                                     &  53 &  40 &  23 & 18 &  7 &  5 \\
\quad Anchoring \& Adjustment       & Stayed anchored on an initial frame or on AI output, adjusting only slightly & Reclaimed authorship of adopted text                          &  40 &  30 &  18 & 14 &  5 &  3 \\
\quad Verification Failure       & Did not check a claim or an AI answer                                        & Checked the source, or adopted checking as a practice         &  13 &  10 &   5 &  4 &  2 &  2 \\
\addlinespace
\rowcolor{gapBrown!30}
\multicolumn{3}{@{}l}{\textit{\WQgaps}}                                                           &  79 &  46 &  37 &  5 & 29 &  8 \\
\quad Requirement Coverage Drift & Lost track of what the task demands; a requirement left unaddressed          & Committed to a claim in place of an open verb                 &  54 &  29 &  23 &  2 & 21 &  8 \\
\quad Ungrounded Claim           & Asserted something without support or evidence                               & Sourced the claim, or narrowed it to what it could carry      &  25 &  17 &  14 &  3 &  8 &  0 \\
\midrule
Total                            &                                                                             &                                                               & 265 & 192 & 140 & 46 & 50 & 29 \\
\bottomrule
\end{tabular}%
}
\end{table*}

\subsection{RQ2: How do nudges impact participant reasoning for each gap type?}

\boxreview{reviewgreen}{M1.2, M9.3} Table~\ref{tab:nudge_types_numbers} summarizes each gap and its nudge outcomes. Single-Path Commitment was the most frequent (119 nudges, 45\%) and Verification Failure the least (13). Acted-on rates ranged from 82.4\% for Ungrounded Claim (14/17 read) to 50.0\% for Verification Failure (5/10), against a pooled rate of 72.9\%.

\subsubsection{\edit{Idea-level nudges were taken up most in the early stage}} Two gaps arose almost entirely while participants were still deciding what to propose. Single-Path Commitment raised 106 of its 119 nudges during brainstorming and Thought Abandonment 13 of 14, together 89\% of the nudges in that stage. Participants acted on 77.6\% of the Single-Path Commitment nudges they read in brainstorming (66 of 85) and 72.7\% of the Thought Abandonment nudges (8 of 11). \edit{Both draw on what participants say, and brainstorming is when
they said the most. A nudge can more easily point to an unexplored option or a dropped thread
when the participant has voiced it first.} P15 recognized ignoring alternatives as a habit of her own: \textit{``when I'm writing
and making different decisions, I feel like that decision is the best. But
sometimes I ignore alternatives''}. P8 valued being asked at all: when \textit{``something asks you about another point of view,
or another method that can be used, it is really helpful to think about''}.

\subsubsection{\edit{Text-level nudges were taken up most in drafting}}

The two writing-quality gaps show the reverse distribution, since neither can fire before text exists.
Requirement Coverage Drift raised 51 of its 54 nudges during drafting and
Ungrounded Claim 24 of 25. These drew the highest action rates of any gap, at 82.4\% for Ungrounded Claim and 79.3\% for Requirement Coverage Drift (23 of 29). Anchoring \& Adjustment followed the same pattern more weakly, raising 26 of its 40 nudges during drafting and drawing
65.0\% action there (13 of 20) against 50.0\% in brainstorming (4 of 8).

These nudges arrived while the text was still being
written. P13, whose nudge caught a divergence between his stated goal and the
section he had just written, explained why timing mattered: \textit{``If I
had veered away from my idea at that stage, it would impact the whole project,
everything that I write after that''}. P16 described the
same immediacy for an unsupported claim: \textit{``I stated a very broad issue
with existing 3D experiences, it wasn't too accurate, so there was a nudge about
that, and I went and expanded on that topic''}.


\subsubsection{Each gap type produced a reasoning change}\label{sec:rq2-reasoning-change}


\new{Of the 140 acted-on nudges, 92 (66\%) were associated with an observable
revision in the participant's reasoning (Section~\ref{sec:reasoning-change}). In the remaining 48,
no such revision was observed: participants agreed without
elaborating, deferred an action they did not take, or forwarded the nudge to
the assistant and adopted its answer.}

We report below how the nudges for each gap type affected participants' reasoning.

\paragraph{\swatch{gapPink} Single-Path Commitment Nudges}

Every participant engaged with this nudge type, acting on 72 nudges in total. \tool{} fired them when a participant kept pursuing one direction while alternatives they had raised aloud went unexplored, prompting them to revisit those alternatives or justify their choice. P6, for example, decided to collect their own data for an experiment on training RLHF models without weighing the use of a published dataset. The nudge arrived seconds later and prompted them to reconsider: \textit{``yeah...if I'm generating thousands of data, and everything has to be written by a human, that's gonna take a long time!!''} In nine cases, participants kept their choice but left the nudge open in the panel in case they \textit{``come back to their initial idea''} [P9].

\paragraph{\swatch{gapPink} Thought Abandonment Nudges}

Five participants acted on eight of these nudges, which fired when a participant dropped an idea, judgment, or intention they had voiced, often after deferring to AI output. Five events recovered abandoned content. In each, the idea returned to active reasoning, and in three, the participant wrote it into a section within about 25 minutes and kept it in the final draft. P9 verbally recommitted to a dropped observation about a novelty problem, saying, \textit{``Yes, this is… I do want to do that''} but the annotation does not show a resolved novelty-section edit. P5 described why this content is otherwise unrecoverable: \textit{``I forget that part?''} The remaining three events corrected drift, redirecting attention to the requirement the participant had left. P14: \textit{``it would say, do you really want to talk about this when the prompt is asking this...''}

\paragraph{\swatch{gapBlue} Anchoring \& Adjustment Nudges} 12 participants acted on 18 of these nudges, which fired when a participant adopted the assistant's framing and adjusted too little from it. Participants had stopped treating that text as the assistant's contribution, so they no longer checked it. P16 named this directly: the \textit{``AI assistant's text is not necessarily high quality, and I needed to add more context to clarify. So this nudge correctly called that out.''} Asked whether he would have caught it himself, he said no, \textit{``because I quickly just scanned the text''} [P16]. The nudges produced three effects. Five caught a mismatch between the assistant's output and the participant's goal. P13 trusted the assistant's praise of his motivation section until a nudge pointed out that it described student literacy while his proposal concerned analysts. Four restored the epistemic status of a claim, as when P6 twice returned his objective from something he would prove to something he would test. Five prompted scrutiny of an assistant-generated plan. P6 recognized a circular experiment and asked the assistant \textit{``how can i prevent circular experiment''} [P6], and P4 said a nudge \textit{``helped me rethink which metric I should use''} [P4].


\paragraph{\swatch{gapBlue} Verification Failure Nudges}

\edit{Eight participants received these nudges and four acted on five of them}, which fired when a claim the
assistant supplied entered the draft without an independent check. Two returned
participants to the source, as when P4 confirmed from memory that FY 2022 was
the first budget cycle after emergency relief ended. Three established
verification as a standing obligation, which the interviews show carrying into participants' work with the assistant. P6 said the nudge told
him to check the full paper instead of blindly copying it, and that on the
\textit{``next prompt, I make sure that it has everything I needed''} [P6]. P7
recalled a nudge asking whether \textit{``this paper is real or not''} [P7], and
P16 re-prompted the assistant for a better motivation \textit{``because of the
nudges''} [P16].



\paragraph{\swatch{gapBrown} Requirement Coverage Drift Nudges}

13 participants acted on 23 of these nudges, which fired when a participant moved on with a requirement still unaddressed.
Nine events replaced an open verb with a commitment, for example, when P4 rewrote an
objective that would \textit{``examine how funding affected preparedness''} into
a claim about the direction of the effect. Six named the affected party, five
built a required structure, and three prompted an audit of the draft against the
requirements. Participants described the change as protecting the argument, not
the format. P13 rewrote a section after a nudge caught it addressing the wrong beneficiary: \textit{``the proposal goal is to improve how analysts interpret the evidence. So I had to rewrite the section to explain what would change for analysts''} [P13]. A nudge told P15 that Task 2 should build on Task 1, and \textit{``I'm like, okay, I didn't think of this''} [P15].

\paragraph{\swatch{gapBrown} Ungrounded Claim Nudges}

Nine participants acted on 14 of these nudges, which fired when a claim in the
proposal rested on recall with no source behind it. The think-aloud showed
whether the participant had consulted anything before writing it. Four events narrowed a claim to
what could be defended, as when P15 changed \textit{``lossless latent space
communication between agents''} to \textit{``minimal loss''} after a nudge
returned her own earlier statement that information loss was inevitable. For
P16, one nudge opened new work: naming a dataset
\textit{``made me think about alternative ways to generate data and new things to add''} [P16].

\new{\paragraph{Forwarding nudges to the assistant.} \boxreview{reviewgreen}{M1.4} In a small share of acted-on nudges (13 of 140, 9\%), three participants [P5, P6, P11] forwarded the nudge to the assistant by pasting its text into the prompt box. Some added their own input: P6 asked how to prevent a circular experiment, and P11 included her own response or draft. Others handed the nudge over as it was, as when P5 asked for a better write-up. With so few cases, we do not draw conclusions about how forwarding affected reasoning.}

\subsection{RQ3: How did participants perceive \tool{}'s impact on their reasoning?}
\label{sec:rq3}

\begin{figure}[ht]
    \centering
    \includegraphics[width=1\linewidth]{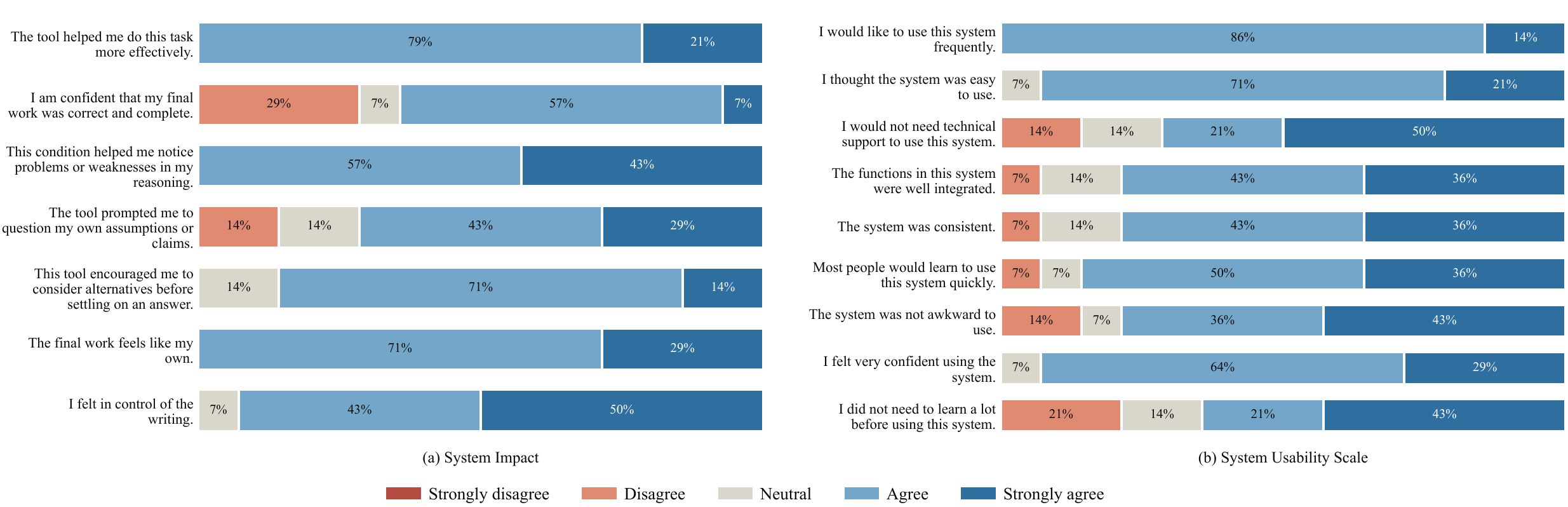}
    \caption{Participant post-task evaluations ($N = 14$). 
  \textbf{(a) System Impact:} Response distributions on writing agency, reasoning, and reflection, and writing quality.
  \textbf{(b) System Usability Scale (SUS):} Ratings on System Usability Scale items. Negatively worded items are reverse-scored so that agreement (blue) consistently indicates a positive outcome across all rows.}
    \label{fig:survey}
    \Description{Two sets of horizontal stacked bars summarize
five-point agreement ratings from 14 participants.
Panel (a) covers task effectiveness, confidence in the
final work, reasoning, reflection, alternatives, ownership,
and control. All participants agree or strongly agree that
the tool improves effectiveness, helps identify reasoning
weaknesses, and that the final work feels like their own. Confidence in
correctness and completeness receives the most mixed
ratings. Panel (b) shows usability ratings, with negatively
worded items reverse-scored. Responses are predominantly
positive, especially for willingness to use the system
frequently and ease of use. Segment labels report
percentages; colors distinguish disagreement, neutrality,
and agreement.}
\end{figure}

We drew on the post-task survey and semi-structured interviews. \edit{Thematic analysis of the interviews identified four ways participants found \tool{} supported their reasoning, reported below.}

\subsubsection{\edit{\tool{} as a kind teacher: how participants conceptualized the tool}}
\label{sec:rq3-mentor}

We asked participants, \textit{``How would you describe this tool using a
metaphor?''} Their answers fell into three roles: an advisor who reviews their
work, a partner for developing ideas, and an instrument they operate.

Six participants [P5, P6, P10, P13, P15, P16] cast \tool{} as a more
experienced reviewer: a PI \textit{``taking a look at [their] paper in real
time''} [P6], \textit{``a senior collaborator who was less directly involved in
the writing, but was involved in reviewing''} [P10], \textit{``a kind teacher
sitting next to you''} [P15], or a mentor \textit{``that tries to guide you''}
[P16].

Five participants [P4, P5, P11, P12, P15] who described the task as generative
saw \tool{} instead as a space for working through ideas: a whiteboard or
\textit{``bouncing ball''} [P4], or \textit{``some sort of friend, or someone
who helps me bounce ideas off\,\ldots{} like a peer''} [P12]. Another five
[P7, P8, P11, P14, P17] placed it outside any social role, as an instrument:
\textit{``like Grammarly\,\ldots{} but not for the context for the content''}
[P11], \textit{``the usefulness of a GPS while driving''} [P14], or a
\textit{``mind map drawing tool''} [P7]. P9 likened the graph panel, which captured his thinking without taking part in drafting, to the \textit{``self-writing magical quill in Harry Potter''} [P9].

Post-task survey ratings matched these conceptualizations
(Figure~\ref{fig:survey}). All 14 participants agreed that \tool{} helped them
work more effectively and notice weaknesses in their reasoning ($M = 4.43$,
$SD = 0.51$), and most agreed it encouraged them to consider alternatives
(12 of 14) and question their assumptions (10 of 14). 
\boxreview{reviewgreen}{M5.2} \edit{All 14 participants reported that the final
work felt like their own ($M = 4.29$, $SD = 0.61$), and 13 reported feeling in control of the writing ($M = 4.43$, $SD = 0.65$).}
 Confidence that the work was correct and complete was the lowest-rated item ($M = 3.43$,
$SD = 0.94$). The mean System Usability Scale score was 76.2 ($SD = 13.1$,
range 50.0--97.5), above the 68-point benchmark~\cite{sauro2011sus}.

\subsubsection{\tool{} surfaced problems participants would not have caught on their own}
\label{sec:rq3-catching}

Twelve of 14 participants [P5-7,9-17] said \tool{} surfaced a problem they would not have
found on their own. These problems took four forms. The
first was errors that a quick re-read skims past [P11, P15, P16], such as a single word that contradicted a constraint: \textit{``it's just one minor word, so you
might not notice''} [P15]. The second was content participants had dropped
rather than misread [P5, P9, P14]: \textit{``I missed that part, and it sort
of brought me back to it''} [P14]. The third was claims participants had not
yet grounded [P6, P7, P17], such as an unverified citation that P6 was
prompted to check against the full paper. The fourth was questions beyond
participants' own repertoire [P10, P12]: \textit{``I don't think I would have thought about those
questions''} [P12]. P13 added that catching such problems early protected the whole project.



\subsubsection{\tool{} returned reasoning participants had voiced but left out of their drafts}
\label{sec:rq3-recovering}

Because \tool{} listened as participants thought aloud, it could return
reasoning they had voiced and then dropped, a form of support that reviewing
a finished draft cannot provide. Six participants [P4, P5, P7, P9, P14, P16]
described this across 10 excerpts, and 3 of them incorporated the recovered
material back into their drafts. Looking back, it restored content or connections lost between speaking and writing.
P5 had stated a threshold condition while brainstorming but lost it by the
write-up, until a nudge told him, \textit{``you said something like this in
the brainstorming, but you didn't say anything in the draft about that.''}
P16 said of his task definitions, \textit{``I knew how they would connect,
but I didn't write it down''} [P16]. Looking forward, recovered reasoning
gave participants material to build on [P4, P7, P9, P14]. P7 used the nudge cards \textit{``to see which branches led to dead ends, and to see if I can work
them back into the proposal''} [P7]. P4, P9, and P14 used recovered material
to expand an objective, synthesize ideas, and get back on track,
respectively.

\subsubsection{Seeing their reasoning laid out helped participants recognize how they think}
\label{sec:rq3-metacognition}

Ten of 14 participants [P4, P6, P8, P9, P12, P13, P14, P15, P16, P17] drew conclusions about how they think. Two of them [P8, P14] explicitly denied gaining self-insight elsewhere in their interviews, so a conservative
count is 8 of 14. These conclusions fell into three roughly equal groups. The
first concerned jumping between ideas (4). For P4, \boxreview{reviewgreen}{M7} \edit{responding to a nudge was revealing}:
\textit{``verbalizing it made me realize how
quickly I jumped to different things''} [P4]. The second concerned drifting
from a stated focus (4), as when P15 valued nudges that told her,
\textit{``you said you were gonna focus on this, but then you're not doing
this.''} The third concerned gaps between thinking and expressing (4), which
P8 located in writing and P17 in speech: \textit{``it's a bit different when
you're thinking compared to when you're trying to say it out loud''} [P17].
P9 concluded that he needs more structure
when brainstorming. P6 began checking the graph nodes against what he had
meant and re-speaking when they did not match, which prompted him to examine how well he had expressed his reasoning.

\section{Discussion}
\label{sec:discussion}

Most AI writing assistants see the artifact and the request, but not the reasoning that produced them. \tool{} instead listens to writers think aloud, reconstructs their reasoning as a graph, and nudges them when that reasoning shows one of six gaps. Across 14 sessions, two-thirds of acted-on nudges \new{(92 of 140)} \boxreview{reviewgreen}{M1.3} \edit{were associated with an observable revision in participants' reasoning}, and participants reported that \tool{} surfaced problems they would not have caught alone. 




\subsection{Designing for Reasoning Rather Than Artifacts}

\boxreview{reviewgreen}{M1.3} \edit{Writing assistants can support reflection on drafts, goals, and interaction histories. \tool{} adds writers' concurrent verbalizations, allowing feedback to refer to earlier thoughts that may not appear in the draft. This extends artifact-based support: for Ungrounded Claims and Requirement Coverage Drift, verbalizations added context about sources and when writers moved on. Reflection could also occur without changing the text, as when participants reconsidered and retained a choice.}

\boxreview{reviewgreen}{M1.3, M5.2}
\new{All 14 participants reported that the finished work felt like their own. Prior work distinguishes perceived ownership from declared authorship~\cite{draxler2024aighostwriter} and connects creative control to writers' values and practices~\cite{biermann2022tool}. Nudges grounded in participants' own words, with revisions left to them, may have supported this perception. However, the finding rests on one survey item, and our study did not isolate what contributed to it. It suggests that reasoning support and perceived ownership coexisted, rather than establishing that the design preserved ownership.}

\edit{The following guidelines address how to ground feedback, represent reasoning, support reflection, and evaluate its effects.}

\subsection{Design Guidelines for Reasoning-Aware Assistance}
\label{sec:disc-design}




\noindent\paragraph{\textbf{D1.} Build feedback on the divergence between what
users say and what they do, rather than on either stream alone.}

\new{Comparing what participants said with what they
wrote surfaced reasoning that neither record shows alone. Six participants had
reasoning returned to them that they had voiced and then dropped.} \boxreview{reviewgreen}{M1.1} A draft does not
record what a choice displaced, and a think-aloud record does not show what
became of an idea, which leaves the writer's reasoning unobservable to systems
that read only the artifact \cite{holstein2023unobservables}. \new{Prior
systems that support users' reasoning have the AI raise the challenge, as
feedback on a written rationale or a competing opinion
\cite{reicherts2025think,ma2025deliberation}.
In \tool{}, the challenge came from the writer's own earlier words. This
combines temporal perspective and comparison, two established resources for
reflection \cite{bentvelzen2022revisiting}, and applies
them to reasoning within a single writing session. Nudges could therefore be
specific without supplying content, which eases the reported trade-off between
actionable feedback and room for the user's own reasoning
\cite{reicherts2025think}. Future systems should treat a divergence as a
commitment the user expressed that a later action leaves unmet, and should
present the user's own words beside the relevant part of the draft so that the
source of the feedback is traceable \cite{nishal2026agency}.}

\noindent\paragraph{\textbf{D2.} \edit{Keep a visible record of the user's
reasoning, and present it at a level of detail users can take in.}}

\new{Showing participants a record of their own
reasoning was useful in itself. Thirteen of 14 participants inspected the
thought graph, most often to check or recall what they had said earlier
(31 of 45 inspections), and at least eight drew conclusions about how they
think. These uses align with prior work
showing that think-aloud preserves decisions that written records leave out
\cite{krosnick2021thinkaloud} and that a record of past activity gives users material to reflect on \cite{fleck2010reflecting,bentvelzen2022revisiting}.}

\new{However, presenting a dense think-aloud record in a form users can take
in remains a challenge. All eight formative participants struggled to
interpret the graph as it grew (C3). Prior work reports the same difficulty
for long LLM responses \cite{jiang2023graphologue}, dictated speech
\cite{lin2024rambler}, and large collections of feedback
\cite{zhang2025friction}, and notes that visual summaries reduce this load at
the cost of context \cite{zhang2025friction}.}

\boxreview{reviewgreen}{M3.2} \new{We chose an interactive node-based view because it is a common way to
externalize structure in HCI systems
\cite{jiang2023graphologue,suh2023sensecape}, but it is one
option among several. Future systems could present the record at multiple
levels of abstraction so that users move between overview and detail
\cite{suh2023sensecape}, condense speech into gists that
users expand on demand \cite{lin2024rambler}, or place reasoning directly on
the draft passages it concerns \cite{zhang2025friction}. Whichever form is
used, systems should keep the record available throughout the task and show by default only the part relevant to the current passage or nudge.}

\noindent\paragraph{\textbf{D3.} Design reflection that cannot be forwarded to
the assistant.}

Forwarding artifact feedback to an assistant is reasonable. Reasoning feedback
is not, but it is equally forwardable.

\boxreview{reviewgreen}{M1.4} \edit{Three participants pasted nudges verbatim into the assistant (Section~\ref{sec:rq2-reasoning-change}), in some cases adding their own question or response and in others adopting what came back.}\new{This aligns with prior work in which writers who copied AI hints
wholesale reported lower ownership of their text \cite{zhang2025friction}. Our
observation adds that the prompt meant to trigger reflection can itself be
handed to the assistant.}

DG2 required every nudge to be self-contained and grounded in the writer's exact context, \edit{which also makes it a ready-made prompt for the assistant.} \new{This extends the reported trade-off in which more specific feedback is easier to act on but leaves less room for the user's reasoning \cite{reicherts2025think}, since specific feedback is also easier to hand to an assistant.} \boxreview{reviewgreen}{M1.1} \edit{We identify three ways future systems could respond. First, a system could ask writers to state their own position before the nudge text can be copied, following cognitive forcing designs \cite{bucinca2021trust}, although this adds friction for every nudge. Second, it could phrase each nudge as a question about a specific draft passage, which loses its meaning when pasted elsewhere but is harder to interpret. Third, a system that sees the writer's exchanges with the assistant could detect a pasted nudge and ask the writer to add their own view, as two participants did without being asked (P6 and P11, Section~\ref{sec:rq2-reasoning-change}). This third option may be the least disruptive, since it leaves writers who answer nudges themselves unaffected.}




\noindent\paragraph{\textbf{D4.} Instrument the process, because the effects
that matter leave no trace in the artifact.}

If a system acts on reasoning, the artifact is the wrong place to look for its
effects. \edit{\edit{In nine Single-Path Commitment cases, participants kept their original choice after a nudge and left the alternative open in the panel, and three participants adopted verification as a standing practice without changing the text at hand (Section~\ref{sec:rq2-reasoning-change}).}}
Six participants recovered reasoning they had voiced and dropped, and only three
wrote it back into the draft \new{(Section~\ref{sec:rq3-recovering})}. An
evaluation based on revisions or text quality would score every one of these
as no effect, and one based on nudge acceptance would score all 140 acted-on
nudges as successes. Our data separates reflection from compliance only
because reasoning change was coded independently of observable action.

Reasoning support should therefore be measured on the process it is meant to
change: whether a decision was made explicitly rather than by default, whether
an alternative was compared before being set aside, whether an AI claim was
checked. \new{A choice kept for a stated reason should count as an outcome,
which levels of reflection can help describe \cite{fleck2010reflecting}.} \boxreview{reviewgreen}{M1.1} This also makes claims about \edit{supporting reasoning
testable}, since outcome gains can conceal what happens to the reasoning
beneath them, as when students with unrestricted model access solved more
problems during practice and fewer once access was removed
\cite{bastani2025generative}.

\subsection{\new{Design Challenges for Think-Aloud-Based
Intervention Systems}}

\boxreview{reviewgreen}{M4.1, M4.2} \new{Think-aloud gives systems access to reasoning that writers
may leave out of their drafts. Krosnick et al.
found that think-aloud captured more detailed design decisions
than written documentation with similar reported effort
\cite{krosnick2021thinkaloud}. Cheng et al. found that designers'
verbalizations helped experts align feedback with their goals
\cite{cheng2026lost}. }

\new{However, speaking throughout a task can interrupt work.
Krosnick et al. found that disruption depended on the task:
some participants found speaking compatible with 3D modelling,
while coding participants reported difficulty explaining and
writing code at the same time \cite{krosnick2021thinkaloud}.
Cheng et al. also found that designers struggled to identify
what to verbalize to obtain useful feedback \cite{cheng2026lost}.
These findings suggest that the value of think-aloud depends
on both the task and the effort of supplying useful information.
Our study required verbalization and therefore does not establish
whether writers would adopt it in everyday work. Positive ratings
of intended use do not resolve this question.}

\boxreview{reviewgreen}{M4.1}
\edit{Future work should examine selective verbalization during focused individual writing, such as brainstorming or reconsidering a decision, rather than assuming continuous speech throughout a session. This may reduce the burden, but its suitability will depend on the work environment, including whether speaking aloud is practical in shared spaces. Selective speech would also limit the reasoning the system can track, and silence must not be treated as evidence of a gap. Longer studies of voluntary use should examine when writers choose to speak and whether the feedback warrants the effort.}

\subsection{Who Benefits}
\label{sec:disc-beyond}

Two caveats bound these results. \boxreview{reviewgreen}{M6} \edit{Some lapses, such as an abandoned thought, are hard for \tool{} to detect
unless the writer voices them}, and instructed think-aloud is not a neutral readout of
thought \cite{ericsson1993protocol}. P4 reported that \textit{``verbalizing it
made me realize how quickly I jumped to different things''} [P4],
\boxreview{reviewgreen}{M7} \edit{describing his reaction to a nudge}, and without a think-aloud-only condition we report our
effects as the combination of speaking and being nudged.

Who benefits most remains open, and prior work points both ways. Scaffolds that
help novices can hinder experts, who already hold the relevant structure
\cite{kalyuga2003expertise}, and experienced professionals are more skeptical
of AI suggestions \cite{reicherts2025think}; P10 found unsolicited advice from
a system unusual, being accustomed to receiving it only \textit{``from someone
who I trust fairly implicitly, such as an advisor''} [P10]. Yet experts reason
more tacitly, so their gaps may be less visible in speech, and they may be more
prone to Single-Path Commitment because they recognize a familiar solution quickly, a habit P15 described.
Our sample cannot adjudicate between these accounts. A related question is
whether such support should fade as users internalize the checks it performs: P6 reported applying a verification nudge to his next prompt, which suggests
internalization can begin within a single session.

\section{Limitations and Future Work}
\label{sec:limitations}

\paragraph{\edit{Separating Think-Aloud from Nudges}}
\boxreview{reviewgreen}{M7, M8} \edit{Without a condition lacking nudges, our study cannot isolate the effect
of thinking aloud from that of the nudges. Responses to individual nudges are
tied to them by content and timing, but survey ratings and participants'
reports of noticing their own reasoning reflect both. The ablation separates
the two inputs for detection only.} \new{Future studies could separate these contributions by comparing think-aloud with an AI assistant but no nudges, nudges generated from the draft alone, and the full \tool{}.}

\paragraph{Session Duration and Later Writing Stages}
\boxreview{reviewgreen}{M9.2} \edit{Our 60-minute sessions allowed participants to reconsider or qualify claims but
restricted checks requiring external sources.}
\new{One participant explicitly reported this barrier for an ungrounded-claim
nudge, though its broader impact is unknown.}
\edit{Future work should follow writers through a full proposal cycle with literature
access to examine completed verification and gaps that develop across sessions.}

\paragraph{\edit{Participant Sample}}
\edit{Our participants were student researchers, and eight of the 14 came from
computer science. The findings may not extend to other disciplines, senior
researchers, or other kinds of writing.}

\paragraph{Scalability of the Reasoning Representation}
The salience gate and topic merging slowed the graph's growth substantially after the formative study, but it still grows faster than some participants could track. Future work
should adapt it to the writer, varying detail and the merge threshold by how
much a participant verbalizes and consults the graph.





\section{Conclusion}

We presented \tool{}, a writing environment that listens as writers think aloud
and surfaces a nudge when what they say diverges from what they write or accept
from AI. Across 14 sessions, participants read most nudges and acted on most
they read, using them to justify choices, recover dropped reasoning, and
question assistant text. \boxreview{reviewgreen}{M5.2} \edit{In the post-task survey, participants
reported that their proposals felt like their own.}
\boxreview{reviewgreen}{M1.3} \edit{Treating reasoning as the object of support can surface lapses
that are difficult to detect from the draft alone.}
\bibliographystyle{ACM-Reference-Format}
\bibliography{References}

\appendix
\section{Gap Detection Rules and Nudge Scheduling}
\label{app:detection}

\boxreview{reviewgreen}{M3.3} \new{This appendix gives the rules and settings behind the pipeline in Section~\ref{sec:pipeline}: what makes \tool{} check for each gap, how long it waits, how it decides that a gap is present or resolved, and when it shows a nudge. We set every value by trial and error during the formative study and the three pilot sessions, adjusting it when nudges came too early, too late, too often, or about the wrong thing. Below we explain the reasoning behind each rule.}

\subsection{Triggers and Observation Horizons}
\label{app:horizons}

\new{Table~\ref{tab:gap-triggers} lists the trigger and observation horizon for each gap. The horizon balances two problems from the formative study. If \tool{} assesses a concern too early, it nudges writers about lapses they were about to fix themselves, since writers monitor and revise their text as they compose~\cite{flower1981cognitive}. If it waits too long, the nudge arrives after the writer has moved on, which formative participants found hard to act on (C2). The right balance depends on how long the resolving behavior takes to appear, so the horizon differs by gap.}

\begin{table}[h]
  \caption{Trigger and observation horizon for each gap.}
  \label{tab:gap-triggers}
  \footnotesize
  \begin{tabular}{@{}p{0.17\linewidth}p{0.47\linewidth}p{0.29\linewidth}@{}}
    \toprule
    \textbf{Gap} & \textbf{Trigger} & \textbf{Observation horizon} \\
    \midrule
    Anchoring \& Adjustment & The assistant replies to the writer. Each reply opens one obligation, which covers both \HAIgaps gaps. & 30\,s, restarted if the writer pastes text from the reply \\
    \addlinespace
    Verification Failure & Same as Anchoring \& Adjustment. & Same as Anchoring \& Adjustment \\
    \addlinespace
    Single-Path Commitment & The writer finishes a section, stops typing for 15\,s after a short edit, talks about searching the literature after 5 minutes without adding to the draft, or develops one idea while leaving others unexplored. & None. At least 30\,s must pass between two obligations for this gap. \\
    \addlinespace
    Thought Abandonment & An LLM check of recent speech and writing suggests that the writer dropped an earlier idea. The check runs after eight new graph nodes or 50\,s, whichever comes first. & 10\,s \\
    \addlinespace
    Ungrounded Claim & The writer completes a paragraph of at least 20 words, and the paragraph or recent speech contains a claim. & None \\
    \addlinespace
    Requirement Coverage Drift & The writer completes a paragraph of at least 20 words, says they are done with a section, or starts working on another section. & None for a completed paragraph or a spoken statement; 60\,s after a change of section, canceled if the writer returns \\
    \bottomrule
  \end{tabular}
\end{table}

\new{\textbf{\HAIgaps gaps.} Checking or revising an assistant's reply takes time: the writer has to read it, compare it with their own plan, and decide what to keep. A 30\,s horizon leaves room for this. Pasting text from the reply is stronger evidence of adoption than reading it, so a paste restarts the horizon, and the assessment then concerns what the writer kept. \tool{} also waits until the writer has used the reply, spoken, or written something, because silence right after a reply shows nothing about how the writer treated it.}

\new{\textbf{Single-Path Commitment.} Each trigger already marks the end of a stretch of work: a finished section, a 15\,s pause, or 5 minutes of searching without writing. These are also moments between subtasks, when an interruption costs the writer less~\cite{iqbal2007understanding,adamczyk2004if}. An extra wait would only push the nudge past this moment, so the horizon is zero. A minimum spacing of 30\,s between obligations keeps one line of thought from producing several obligations in a row.}

\new{\textbf{Thought Abandonment.} The LLM check reads earlier activity, so the idea has already gone unaddressed for some time when the obligation opens. A short 10\,s horizon only catches a writer who returns to the idea right away. Running the check after eight nodes or 50\,s keeps it close to the moment the idea was dropped without calling the model for every node.}

\new{\textbf{\WQgaps gaps.} A claim or a section is judged once the writer treats the text as finished, because unfinished text often lacks sources or requirements that the writer is about to add. \tool{} therefore checks these gaps on completed paragraphs instead of opening an obligation, and the completion rule plays the role of the horizon. A paragraph counts as complete when the writer leaves it, or when it ends in a full sentence and has not changed for 8\,s. The 20-word minimum skips headings and fragments. When the writer moves to another section, \tool{} waits 60\,s and requires at least two new graph nodes in that section, because writers often glance at another section and come back. A spoken statement that a section is done shows the writer's intention directly, so it needs no wait.}

\new{\textbf{Start of the task.} \tool{} opens no \BCgaps obligation and shows no nudge in the first 60\,s. Writers spend this time reading the task, and early speech gives too little context to judge.}

\subsection{Confirming and Resolving Gaps}
\label{app:criteria}

\new{When the horizon ends, the agent for that family applies the criteria in Table~\ref{tab:gap-criteria}. It reads up to 12 recent nodes from each graph and returns a decision, a confidence score from 0 to 1, a severity rating, and the nudge text. \tool{} confirms the gap if the confidence is at least 0.55 and the gap can be tied to a section of the proposal. One threshold for all gaps gave a single setting to adjust between missed gaps and false alarms; an earlier version used stricter thresholds for low-severity gaps, but the agent rated most gaps as low severity, so real gaps were discarded. A nudge must point to a section of the draft (DG2), so a gap that cannot be placed is not shown.}

\new{If the agent finds no \BCgaps gap, it checks once more when new activity arrives, because the first check can come before the evidence that decides the case. For the \HAIgaps gaps, it checks each reply once and reports at most one gap. A claim from the assistant is a Verification Failure and a claim from the writer is an Ungrounded Claim, so the same sentence never produces both.}

\new{After confirming a gap, \tool{} keeps checking whether the writer has addressed it. Each time related activity appears, an LLM judge compares that activity with the last column of Table~\ref{tab:gap-criteria}. Reading the nudge, letting time pass, or writing about something else does not resolve a gap. The writer does not need to have read the nudge: if they fix the issue on their own, the card turns gray, so they are not asked about something they have already resolved (DG1).}

\begin{table}[h]
  \caption{Criteria for confirming, excluding, and resolving each gap.}
  \label{tab:gap-criteria}
  \footnotesize
  \begin{tabular}{@{}p{0.13\linewidth}p{0.27\linewidth}p{0.25\linewidth}p{0.26\linewidth}@{}}
    \toprule
    \textbf{Gap} & \textbf{Confirmed when the writer\ldots} & \textbf{Not flagged when the writer\ldots} & \textbf{Resolved when the writer\ldots} \\
    \midrule
    Anchoring \& Adjustment & follows the assistant's framing, which differs from their own earlier intent, with little adjustment. & uses the assistant only for wording, or its framing matches their stated plan. & compares the framing with their own goal, revises away from it, or explains why it is right. \\
    \addlinespace
    Verification Failure & keeps or builds on a factual claim from the assistant without an independent check. & checks the claim, takes only wording or structure, or the claim is common knowledge. & checks the claim against an independent source, adds evidence, narrows it, or drops it. \\
    \addlinespace
    Single-Path Commitment & stays with one direction that shapes the proposal and leaves relevant alternatives unexplored. & is continuing to write as usual, is choosing wording, or has already chosen by explicit criteria. & develops an alternative, considers an opposing view, states a reason for the choice, or names a limitation. \\
    \addlinespace
    Thought Abandonment & drops their own idea to defer to the assistant or ease anxiety, without a reasoned change. & moves on to another section, or deliberately prioritizes another direction. & returns to their own criterion, explains the change, or revises the text toward their intent. \\
    \addlinespace
    Ungrounded Claim & states a central, non-obvious fact with no source, citation, or calculation. & states common knowledge or describes their own plan. & supports, corrects, or narrows the claim, or stops relying on it. \\
    \addlinespace
    Requirement Coverage Drift & leaves out a stated requirement of the section. & explains why the requirement does not apply, or the issue is only formatting or style. & addresses the requirement or explains why it does not apply. \\
    \bottomrule
  \end{tabular}
\end{table}

\subsection{Nudge Scheduler}
\label{app:scheduler}

\new{The Nudge Scheduler decides when a confirmed gap appears as a nudge. Formative participants lost their train of thought when feedback arrived mid-composition (C1), so the scheduler limits how often nudges appear and how many accumulate. It adds one nudge to the panel at a time. When several are ready, an LLM moderator removes those that repeat each other, and the scheduler picks the one with the highest severity, since severity reflects how far an unaddressed lapse would carry into the rest of the proposal. Ties go to \HAIgaps gaps, then \BCgaps gaps, then \WQgaps gaps, and then to the gap with the higher confidence. Lapses in using the assistant and in reasoning leave no trace in the draft, so a writer is unlikely to find them later without help. Writing-quality issues stay visible in the text and can still be found on rereading. The other nudges wait in a queue. Table~\ref{tab:scheduler} lists each limit and the reason for it.}

\new{The gap families that the scheduler shows, and some of its limits, change over the course of a session. Table~\ref{tab:scheduler} gives the values at the start of the task.}

\begin{table}[h]
  \caption{Nudge Scheduler settings and their rationale.}
  \label{tab:scheduler}
  \footnotesize
  \begin{tabular}{@{}p{0.22\linewidth}p{0.24\linewidth}p{0.48\linewidth}@{}}
    \toprule
    \textbf{Rule} & \textbf{Setting} & \textbf{Rationale} \\
    \midrule
    Delay before the first nudge & 60\,s & Writers first read the task, and early activity gives too little context to judge. \\
    \addlinespace
    Time between any two nudges & At least 30\,s & Gives the writer time to read one nudge and return to their work before the next appears. \\
    \addlinespace
    Time between two nudges from the same family & At least 60\,s & Several nudges of the same kind in a row can read as repetition and lose the writer's attention. \\
    \addlinespace
    Time between two nudges about the same issue & At least 120\,s & Raising the same issue again right away feels like nagging and leaves the writer no time to address it. \\
    \addlinespace
    Repeated nudges & Removed if they closely match a nudge from the last 5 minutes & A nudge that repeats a recent one adds no information. \\
    \bottomrule
  \end{tabular}
\end{table}

\section{Technical Evaluation Measures}
\label{app:technical-evaluation}

\new{This appendix explains how we scored the simulated sessions in Section~\ref{sec:technical-evaluation}. Each of the 30 sessions contained 12 planted gap episodes, two per gap type, and 12 matched control episodes in which the writer reasoned soundly. A planted gap counted as detected once, by the first shown nudge of the same gap type that matched it.}

\new{Precision is conservative: any shown nudge that was not the first match to a planted gap counts as a false positive, including follow-up nudges on the same gap and nudges outside the labeled episodes. The control figure (5 of 360) counts only nudges of the matching gap type. The two measures therefore cover different sets of nudges: precision covers every nudge shown during a session, while the control figure covers only the matched control episodes.}

\end{document}